\documentclass[11pt,a4paper]{article}

\usepackage[T1]{fontenc}
\usepackage[utf8]{inputenc}
\usepackage{babel}
\babelprovide[import,main]{ngerman}
\usepackage{lmodern}
\usepackage{microtype}
\usepackage[margin=2.6cm]{geometry}
\usepackage{setspace}
\usepackage{graphicx}
\usepackage{placeins}
\usepackage{booktabs}
\usepackage{tabularx}
\usepackage{enumitem}
\usepackage{csquotes}
\usepackage{siunitx}
\usepackage{tcolorbox}
\usepackage[hidelinks]{hyperref}
\usepackage{url}
\graphicspath{{.}{../figures/}{../assets/}}

\newtcolorbox{kernpunkte}[1][Kernpunkte]{
  colback=gray!10,
  colframe=gray!40,
  colbacktitle=gray!20,
  coltitle=black,
  arc=1mm,
  boxrule=0.4pt,
  left=8pt,right=8pt,top=6pt,bottom=6pt,
  fonttitle=\bfseries,
  title={#1},
  before skip=1.4em,
  after skip=0.6em
}

\title{Werkzeugkompetenz und Urteilskraft\\[0.35em]
\large Kritisches Denken als Bildungsziel im Zeitalter der KI}
\author{Prof. Dr. Julian Kunkel\\[0.2em]
\small Koordinator des KI-Servicezentrums KISSKI, Georg-August-Universität Göttingen}
\date{November 2026}

\begin{document}
\maketitle

\begin{abstract}
\noindent
Künstliche Intelligenz verändert nicht nur Forschung und Arbeitswelt, sondern
auch die Erwartungen an akademische Bildung. Die Herausforderungen sind nicht
grundsätzlich neu: Jede Generation hat Werkzeuge erlebt, die vertraute
Tätigkeiten verändert haben. Anders sind Tempo, Reichweite und Qualität des
Wandels -- und die Intransparenz, Machtkonzentration und globale
Gleichzeitigkeit, in der er sich vollzieht.

Das erzeugt Ängste und Frustration, die ernst genommen werden müssen. Ich bin
überzeugt, dass wir gestalten können -- aber nur, wenn wir es aktiv tun.
Reagieren reicht nicht: Der Wandel wird nicht dadurch besser, dass wir ihn
aushalten. Wir müssen ihn mitgestalten: in der Lehre, in den Prüfungen, in den
Regeln und in der Infrastruktur. Die Universität muss sich selbst neu-erfinden und transformieren, 
gleichzeitig darf sie ihre Lehre nicht auf die Vermittlung von KI-Werkzeugen reduzieren. 
Im Zentrum müssen Fragekompetenz, kritisches Denken, Urteilskraft,

gesunder Menschenverstand, Reflexion und Verantwortung stehen.

Zugleich muss die Universität KI ermöglichen: mit klaren Regeln und einem
Code of Conduct, der nicht verbietet, sondern festlegt, welche Werkzeuge wann
zugelassen sind; mit Zugang für alle Studierenden; mit formativen Prüfungen;
und mit offenen, souveränen Infrastrukturen. Die Verschiebung von Kompetenzen
durch Technologie, der Wandel von MINT-Berufen, das Verhältnis von MINT und
Geisteswissenschaften, drei institutionelle Szenarien sowie das Konzept integrierter
Forschungsumgebungen werden zusammengeführt. Daraus folgen sechs Empfehlungen
für Curricula, Prüfungsformate, die Rolle der Lehrenden und die institutionelle
Governance. Nachhaltigkeit und Barrierefreiheit werden als
Querschnittskriterien eingeordnet. Informations- und Erfahrungsaustausch,
Veranstaltungen und kritische Stimmen sind Teil dieser Gestaltung
-- auf Augenhöhe und mit dem Anspruch, den Weg selbst zu bestimmen.
\end{abstract}

\noindent\textbf{Schlagwörter:} Künstliche Intelligenz, Noimozän,
Kompetenzverschiebung, Hochschullehre, kritisches Denken, Urteilskraft,
Mitgestaltung, Code of Conduct, technologische Souveränität, Integrated Science
Environments, akademische Bildung, Ressourcenverbrauch.

\section{Einleitung}

Künstliche Intelligenz ist keine weitere Softwarekategorie, die sich in
bestehende Abläufe einfügt. Sie verändert, welche Tätigkeiten automatisiert
werden können, welche Expertise knapp wird und welche Erwartungen an
akademische Arbeit gestellt werden. Für die Universität ist das eine doppelte
Herausforderung: Sie muss Forschung ermöglichen, die zunehmend mit KI
arbeitet, und sie muss Studierende auf eine Arbeitswelt vorbereiten, deren
Rollen sich schneller verändern als Curricula.

Die öffentliche Debatte oszilliert zwischen Utopie und Dystopie
\cite{tegmark} und konzentriert sich dabei häufig auf Werkzeuge, Produktivität
und Prüfungstäuschung. Das greift zu kurz. Die eigentliche Frage lautet, was
akademische Bildung bedeutet, wenn Routinetätigkeiten -- Textproduktion,
Programmierung, Datenauswertung, Recherche -- in großem Umfang an Maschinen
delegiert werden können. Wenn die Universität darauf nur mit Werkzeugtraining
antwortet, erzieht sie zu Konsumenten. Mit Werkzeugtraining ist dabei die
isolierte Anwendungsschulung gemeint, nicht jede Werkzeugnutzung; auch ein guter
Werkzeugkurs kann Teil einer Bildung sein, die auf Urteilskraft zielt. Wenn sie
kritisches Denken, Fragekompetenz, Urteilskraft, gesunden Menschenverstand und
Verantwortung in den Mittelpunkt stellt, erzieht sie zu Gestaltern.

Urteilskraft meint im Folgenden die Fähigkeit, unter Unsicherheit Annahmen zu prüfen,
Evidenz zu gewichten und zu einer begründeten Entscheidung zu kommen.
Kritisches Denken bezeichnet die Praxis, diese Prüfung methodisch zu vollziehen;
Fragekompetenz die Fähigkeit, ein Problem so zu formulieren, dass es bearbeitbar
wird. Gesunder Menschenverstand ist die Fähigkeit, Größenordnungen, Kosten und
Folgen auf Plausibilität zu prüfen. Die Begriffe werden im Text nicht synonym
verwendet: Fragekompetenz konstituiert das Problem, kritisches Denken prüft es
methodisch, Urteilskraft entscheidet situativ, gesunder Menschenverstand prüft
die Plausibilität.

Der Eindruck, KI verändere die Lehre, mag zutreffen; in der Sache ist er nicht
neu. Jede Generation hat Werkzeuge erlebt, die vertraute Tätigkeiten verschoben
haben. Neu ist, wie schnell, wie breit und wie undurchsichtig das geschieht:
Modelle werden in Monaten ausgetauscht, ihre Wirkung ist schwer zu prüfen, und
die Kontrolle über Daten und Rechenressourcen liegt bei wenigen Anbietern.
Ich lese die gegenwärtige Debatte als Ausdruck von Ängsten und Frustration:
Studierende
fürchten um ihre Berufsperspektive, Lehrende sehen ihre Arbeit umgedeutet,
Beschäftigte verlieren ihre Stellen. Solche Gefühle sind keine Schwäche und kein
Randphänomen; sie gehören zur Lage und müssen ernst genommen werden. Wer sie
ignoriert, verliert die Menschen, die den Wandel tragen sollen.

\subsection{Noimozän als Denkfigur}

Die Denkfigur des \emph{Noimozäns} bündelt diese Verschiebung. Gemeint ist
kein offizielles geologisches Zeitalter, sondern ein Kulturzeitalter, in dem
Wissen, Vernetzung und KI zur prägenden Kraft werden. Der Begriff lehnt sich an
die Noosphäre an -- die Sphäre des kollektiven Denkens, wie sie auf Teilhard de
Chardin und Vernadsky zurückgeht \cite{teilhard,vernadsky}. Noimozän bezeichnet
damit eine Perspektive, keinen Zustand, der einfach eintritt: Wie
verändert sich Gesellschaft, wenn Wissen und Denkleistung durch KI-Systeme allgegenwärtig
werden?

Der Unterschied zum Anthropozän ist wichtig. Das Anthropozän beschreibt die
planetare Wirkmacht des Menschen; das Noimozän fragt nach der Wirkmacht des
Denkens, der Daten und der Maschinen. Es ist keine technozentrische
Fortschrittserzählung. Im Gegenteil: Je mehr Entscheidungen an KI delegiert
werden, desto wichtiger werden Deutung, Urteilskraft und Verantwortung. Die
Noosphäre ist deshalb ein Raum, in dem der Mensch seine Rolle neu bestimmen
muss, kein Ort, an dem er verschwindet.

Für die Universität ist diese Denkfigur zentral, weil sie den Auftrag der
Universität verschiebt: Nicht nur Wissen zu vermitteln, sondern Wissen zu
prüfen, zu deuten und verantwortlich zu gebrauchen. Noimozän ist damit kein
Prognosebegriff, sondern ein heuristischer Rahmen, der die Fragen dieses Papiers
strukturiert. Operationalisiert heißt das für die Lehre: Studierende müssen
lernen, die Bedingungen der Wissensproduktion mitzudenken -- welche Daten,
Modelle, Institutionen und Machtverhältnisse ein Ergebnis ermöglichen und wer
die Folgen trägt.

\subsection{Zur Anlage des Papiers}

Das Papier unterscheidet bewusst drei Ebenen:
\begin{itemize}[leftmargin=1.5em,itemsep=0.15em]
  \item \textbf{Fakten und empirische Befunde}: sie werden mit Quellen zitiert.
  \item \textbf{Erfahrung und fachliche Einschätzung}: sie wird als solche
        kenntlich gemacht.
  \item \textbf{Szenarien und Prognosen}: sie sind Denkfiguren, keine
        Tatsachenbehauptungen.
\end{itemize}
Die Ebenen werden im Text getrennt. Wo ich von gesichertem Wissen abweiche,
kennzeichne ich das als Einschätzung, Szenario oder Prognose -- nicht als Fakt.
Das gilt auch für empirisch klingende Aussagen, die nur als Illustration dienen;
sie sind im Text entsprechend gekennzeichnet.
Wenn im Folgenden von der Hochschule die Rede ist, meint das die Institution in
ihrer Gesamtheit; wo die Forschungsuniversität gemeint ist, steht Universität.
Die Empfehlungen richten sich an Hochschulen insgesamt; der Fokus liegt auf
forschungsstarken Universitäten, weil dort Forschung und Lehre eng gekoppelt
sind. Befunde zu HAW werden kenntlich gemacht.

Die Argumentation entfaltet sich in mehreren Schritten. Zuerst wird der Stand
der Debatte skizziert. Sodann wird gefragt, wie Technologie Kompetenzen
verschiebt. Anschließend wird der Wandel der Arbeit und der Fächer beschrieben.
Danach wird gefragt, was trotz Automatisierung bleibt. Anschließend werden die
Konsequenzen für die Lehre entfaltet und die Hochschule als
Institution betrachtet. Es folgen die \emph{Integrated Science Environments} als
Beispiel dafür, wie sich die Rolle des Computers verändert. Nachhaltigkeit wird
anschließend als Querschnittsbetrachtung eingeordnet. Den Schluss bilden drei
institutionelle Szenarien, meine persönliche Prognose, die Grenzen der
Argumentation und das Fazit mit konkreten Empfehlungen.

\begin{kernpunkte}
\small
\begin{itemize}[leftmargin=1.2em,itemsep=0.15em,topsep=0.2em]
  \item \textbf{Ausgangslage:} KI verändert Tätigkeiten, Expertise und
        Erwartungen; die Universität muss Forschung ermöglichen und auf
        veränderte Rollen vorbereiten.
  \item \textbf{Leitfrage:} Was bedeutet akademische Bildung, wenn
        Routinearbeit an Maschinen delegierbar wird?
  \item \textbf{These:} Isoliertes Werkzeugtraining erzieht zu Konsumenten; kritisches
        Denken, Fragekompetenz und Urteilskraft erziehen zu Gestaltern.
  \item \textbf{Begriffe:} Urteilskraft, kritisches Denken und Fragekompetenz
        werden getrennt definiert und nicht synonym verwendet.
  \item \textbf{Rahmen:} Noimozän als heuristische Denkfigur; Fakten,
        Einschätzungen und Szenarien bleiben getrennt.
\end{itemize}
\end{kernpunkte}

\section{Wie andere den Wandel deuten}

Die Debatte über KI und Gesellschaft ist kein einheitlicher Block. Vier
Positionen lassen sich unterscheiden, die jeweils andere Akzente setzen.

\paragraph{Techno-Optimismus.}
Brynjolfsson und McAfee deuten KI als General-Purpose-Technologie, die
Produktivität steigert und menschliche Arbeit ergänzt \cite{brynjolfsson}. Ihre
Perspektive macht die Chancen sichtbar. Sie unterschätzt aber, wie ungleich
Produktivitätsgewinne verteilt werden und wie stark institutionelle Regeln
darüber entscheiden, ob KI menschliche Arbeit ergänzt oder ersetzt.

\paragraph{Politische Ökonomie.}
Acemoglu und Johnson betonen, dass technologische Entwicklung kein Schicksal
ist, sondern von Macht, Institutionen und Gegenmacht geprägt wird
\cite{acemoglu}. Der WEF Future of Jobs Report 2025 erwartet, dass sich bis 2030
rund 39\,\% der Kernkompetenzen der Beschäftigten verändern, und nennt Skill
Gaps als größtes Hindernis für Unternehmen \cite{wef}; entscheidend ist aber,
wer die Richtung der Technologie bestimmt. Diese Perspektive erklärt Ungleichheit,
bietet aber noch keine konkrete Didaktik.

\paragraph{Kritische KI-Forschung.}
Crawford beschreibt KI als extraktive Infrastruktur: Sie braucht Daten, Arbeit,
Rohstoffe und Energie und ist nicht neutral \cite{crawford}. Diese Sicht
schärft den Blick für Macht, Ausbeutung und ökologische Kosten. Sie bleibt
jedoch oft bei der Kritik stehen und sagt wenig darüber, wie Hochschulen
Gestaltungskompetenz aufbauen können.

\paragraph{Sicherheit und menschliche Kontrolle.}
Russell und Tegmark fragen nach Alignment, Kontrolle und menschlichen Werten
\cite{russell,tegmark}. Sie erinnern daran, dass technische Fähigkeit nicht mit
Verantwortbarkeit gleichzusetzen ist. Ihr Fokus liegt auf Systemen und Risiken;
die sozialen und institutionellen Bedingungen der Wissensproduktion bleiben
sekundär.

\paragraph{Synthese.}
Für dieses Papier folgt daraus eine mittlere Position: KI hat Züge einer
General-Purpose-Technologie, aber ob sie sich als solche entfaltet, ist selbst
politisch und institutionell bedingt. Der Deutsche Ethikrat fragt, ob die
Delegation an KI verantwortliches Handeln und menschliche Autorschaft erweitert
oder vermindert \cite{ethikrat}; Autonomie, Demokratie und Gleichheit sind dabei
leitende Gesichtspunkte. Die Universität muss deshalb beides tun: die Chancen der
Technologie nutzen und die Bedingungen ihrer Verantwortbarkeit mitgestalten.

\begin{kernpunkte}
\small
\begin{itemize}[leftmargin=1.2em,itemsep=0.15em,topsep=0.2em]
  \item \textbf{Vier Positionen:} Techno-Optimismus, politische Ökonomie,
        kritische KI-Forschung, Sicherheit und menschliche Kontrolle.
  \item \textbf{Bilanz:} Jede Sicht erklärt einen Aspekt; keine liefert allein
        eine Didaktik oder Governance.
  \item \textbf{Mittlere Position:} KI hat Züge einer General-Purpose-Technologie,
        ihre Entfaltung ist politisch und institutionell gestaltbar.
  \item \textbf{Maßstab:} Chancen nutzen und Verantwortbarkeit mitgestalten --
        verantwortliches Handeln und menschliche Autorschaft, orientiert an
        Autonomie, Demokratie und Gleichheit.
\end{itemize}
\end{kernpunkte}

\section{Der Wandel der Arbeit und die neue Rolle der Fächer}

\subsection{Technologie und Kompetenzverschiebung}

Technologie ersetzt selten nur eine einzelne Tätigkeit. Sie verändert, welche
Tätigkeiten überhaupt noch ausgeübt werden, welche Kompetenzen knapp bleiben und
welche neuen Abhängigkeiten entstehen. Drei Muster lassen sich unterscheiden:
Sie \emph{ersetzt} Routinen, sie \emph{erweitert} Handlungsspielräume, und
sie \emph{verschiebt} die Anforderungen an Urteil und Verantwortung. Wer diese
Muster auseinanderhält, vermeidet zwei Fehler: die Annahme, Technologie mache
Kompetenzen einfach überflüssig, und die Annahme, sie könne Urteilskraft
ersetzen. Die folgenden Beispiele sind Illustrationen, keine systematische
Technikgeschichte; sie zeigen das Muster, nicht die ganze Geschichte.

\paragraph{Kartenlesen und Navigation.}
Früher gehörte das Kartenlesen zu den alltäglichen Fertigkeiten: Wer sich nicht
auskannte, verfuhr sich, und wer allein unterwegs war, musste Umwege und
mühsame Orientierung in Kauf nehmen. Navigationsgeräte und Google Maps haben
das verändert. Viele Menschen bewältigen heute mit dem Auto Strecken, die sie
ohne technische Unterstützung nicht zurückgelegt hätten; auch wer im Kartenlesen
wenig geübt ist, kann allein größere Distanzen fahren. Das ist ein realer
Kompetenzgewinn, kein bloßer Verlust. Zugleich verschiebt sich, welche
Kompetenzen relevant sind: An die Stelle des schrittweisen Abgleichens von Karte
und Straße tritt das Prüfen, ob die vorgeschlagene Route zur Wirklichkeit passt.
Wer die Technik ohne Reflexion nutzt, folgt blind. Immer wieder wird von
Menschen berichtet, die der Route blind folgten und im Wasser oder auf einem
Acker landeten, weil die Daten nicht stimmten. Solche Beispiele sind keine
Anekdoten über Dummheit; sie zeigen, dass die Technik das Kartenlesen ersetzt,
aber nicht das Urteil darüber, ob die Route plausibel ist.

\paragraph{Rechnen und Taschenrechner.}
Ähnlich verhält es sich mit dem Rechnen. Der Abakus, die schriftlichen
Rechenverfahren und später der Taschenrechner haben Routinen übernommen, ohne
das Verständnis der Grundrechenarten überflüssig zu machen. Wer Größenordnungen
schätzen, Ergebnisse plausibilisieren und Fehler erkennen will, muss weiterhin
verstehen, was die Maschine tut. Der Rückgang reiner Rechenfertigkeit, über den
populäre Beiträge berichten, ist deshalb für sich genommen kein Verlust, solange
das Verständnis dafür erhalten bleibt, was gerechnet wird und ob das Ergebnis
stimmen kann \cite{frrechnen}. 
Gleichzeitig werden in der Grundschule diese Kompetenzen weiter gelehrt und trainiert.
Wer schlussfolgert, dass dies Kompetenzen überflüssig seien weil es den Taschenrechner gebe, liegt falsch.  
Die Tabellenkalkulation hat das Rechnen im Beruf
verändert, aber nicht das Verständnis von Bilanzlogik, Modellannahmen und
Plausibilität ersetzt. Die relevante Kompetenz verschiebt sich vom Ausführen
zum Prüfen und Modellieren allerdings werden sie weiterhin von den Grundlagen beigebracht.

\paragraph{Lesen, Schreiben und Gedächtnis.}
Auch Schrift und Druck haben Kompetenzen verschoben. Externes Gedächtnis,
standardisierte Texte und massenhafte Vervielfältigung haben das Auswendiglernen
entlastet, aber das Lesen und Schreiben nicht ersetzt. Ghostwriting hat es immer
gegeben; neu ist, dass eine Maschine den Text in Sekunden erzeugt. Wer Texte nur
konsumiert, ohne sie zu verstehen, verliert die Fähigkeit, Quellen zu prüfen,
Argumente zu rekonstruieren und Verantwortung für das eigene Schreiben zu
übernehmen. Textverarbeitung und KI-Textgenerierung wiederholen dieses Muster:
Sie übernehmen Routinen der Formulierung, aber nicht die Prüfung von Quellen,
die Begründung von Aussagen und die Autorschaft.

\paragraph{Weitere Beispiele.}
Suchmaschinen haben das Finden von Informationen erleichtert, aber das Bewerten
von Quellen nicht ersetzt. Übersetzungswerkzeuge haben Sprachbarrieren gesenkt,
aber interkulturelle Urteilskraft nicht überflüssig gemacht. CAD hat das
technische Zeichnen verändert, aber nicht das Verständnis von Konstruktion,
Toleranzen und Materialien ersetzt. Statistiksoftware hat die Auswertung
beschleunigt, aber nicht die Modellwahl und die Interpretation der Ergebnisse
übernommen. In allen Fällen gilt: Die Technik erweitert den Handlungsspielraum
und verschiebt zugleich, welche Kompetenz knapp wird.

\paragraph{Medizin und Triage.}
Auch in der Medizin verschieben sich Aufgaben. KI-Systeme können bei klar
umgrenzten Befunden unterstützen -- etwa bei der Auswertung von Bildern und
EKG-Daten oder bei der Beurteilung von Hautveränderungen -- und Routinebefunde
schneller vorfiltern. In Großbritannien gehört es in der Primärversorgung und in
der Telefontriage vielfach zur Rolle von Pflegekräften, zu entscheiden, ob ein
Arzttermin nötig ist und in welche Versorgung Patientinnen und Patienten
gehören. Das entlastet Ärztinnen und Ärzte und kann Wartezeiten verkürzen; ob es
insgesamt produktiver ist, hängt von Qualität, Dokumentation und Haftung ab. Zugleich
verändert sich das Kompetenzprofil: Ärztinnen und Ärzte werden stärker zu
Gutachtern und Verantwortlichen für unklare Fälle; Pflegekräfte brauchen
erweiterte diagnostische und kommunikative Kompetenzen; KI-Systeme müssen
erkennen lassen, wann sie unsicher sind. Die einfache Diagnose wird
delegierbar, die Verantwortung für die Grenze zwischen einfacher und schwieriger
Entscheidung nicht.

Tabelle~\ref{tab:kompetenzverschiebung} fasst die Muster zusammen.

\begin{table}[htbp]
\centering
\footnotesize
\begin{tabularx}{\textwidth}{>{\raggedright\arraybackslash}p{3.0cm}>{\raggedright\arraybackslash}p{3.2cm}>{\raggedright\arraybackslash}X>{\raggedright\arraybackslash}p{3.3cm}}
\toprule
\textbf{Technik} & \textbf{Ersetzte Routine} & \textbf{Neue relevante Kompetenz} & \textbf{Neues Risiko}\\
\midrule
Navigation & Kartenlesen & Route prüfen, Plausibilität & blindes Folgen\\
Taschenrechner & Kopfrechnen & Schätzen, Prüfen, Modellieren & Scheingenauigkeit\\
Text-/KI-Werkzeuge & Formulieren, Rechtschreibung & Strukturieren, Quellen prüfen, Autorschaft & Oberflächlichkeit, Urheberschaft\\
Suchmaschine & Finden von Informationen & Bewerten, Triangulieren & Filterblasen, Fehlinformation\\
Übersetzung & Fremdsprachenroutine & Interkulturelles Urteil & Missverständnisse\\
CAD & Technisches Zeichnen & Konstruktion, Toleranzen, Material & Konstruktionsfehler\\
Statistiksoftware & Berechnung & Modellwahl, Interpretation & Scheinkorrelation\\
KI-Diagnostik & Standardbefunde & Befunde prüfen, Grenzen erkennen & falsche Sicherheit, Haftung\\
Pflege-Triage & Arzttermin als erster Schritt & Priorisieren, Kommunizieren & Fehleinschätzung, ungleicher Zugang\\
\bottomrule
\end{tabularx}
\caption{Beispiele für Technik, verschobene Kompetenzen und neue Risiken}
\label{tab:kompetenzverschiebung}
\end{table}
\FloatBarrier

Die Beispiele erzählen keine lineare Verlustgeschichte. Sie zeigen eine
Umverteilung von Kompetenzen: Was an einer Stelle wegfällt, wird an anderer
Stelle wichtiger -- und die neuen Kompetenzen sind nicht automatisch vorhanden.

Für die Universität folgt daraus keine Verteidigung alter Routinen um ihrer
selbst willen. Kartenlesen, Kopfrechnen und die Fähigkeit, einen Text zu
verstehen, sind nicht deshalb wichtig, weil sie früher wichtig waren, sondern
weil sie die Basis dafür bilden, technische Ausgaben zu prüfen, Grenzen zu
erkennen und Verantwortung zu übernehmen. Die Universität sollte deshalb nicht
Werkzeuge und Routinen konservieren, sondern die Kompetenzen stärken, die auch
dann tragen, wenn das Werkzeug wechselt: Fragen formulieren, Lösungsansätze
entwickeln, Ergebnisse prüfen, Quellen gewichten, Modelle verstehen und Folgen
beurteilen.

\subsection{Was die Daten zeigen}

Mit diesem Muster im Hintergrund lässt sich der gegenwärtige Wandel genauer
beschreiben. Die Veränderung erscheint schnell und unübersichtlich. Eine Befragung von 817
MINT-Erwerbstätigen in Deutschland im Sommer 2026 (YouGov im Auftrag der
Personalberatung SThree) zeigt: 38,4\,\% der Befragten erlebten in den
vergangenen zwölf Monaten nach eigener Angabe KI-bezogene Teamabgänge. Als
Hauptgrund für die Abgänge nannten 52,2\,\% der Betroffenen, ihre Arbeit habe
sich \enquote{bis zur Unkenntlichkeit} verändert; 46,5\,\% beklagten fehlende
Entwicklungsperspektiven; für 36,9\,\% war die Arbeitslast nicht mehr tragbar
\cite{faz}. Gleichzeitig berichten 66,8\,\% der KI-Nutzenden von höherer
Teamproduktivität. Ich lese die Befragung als Hinweis auf einen Umbruch, nicht
als Randbefund: Arbeit, Rollen und Qualifikationsanforderungen verändern sich
gleichzeitig. Die Befunde sprechen dafür, die bisherige Praxis zu überprüfen. Die
Befragung gibt einen qualifizierten Einblick in die Erfahrungen von 817
Erwerbstätigen; repräsentativ für alle MINT-Beschäftigten ist sie nicht. Der genannte WEF-Bericht
ist eine globale Arbeitgeberbefragung und kein Beleg für einen Rückgang der
Programmierbeschäftigung in Deutschland.

Deutschland geht in diese Verschiebung mit einem Digitalisierungsrückstand. In
einer repräsentativen Bitkom-Befragung von 603 Unternehmen ab 20 Beschäftigten
bezeichneten sich im März 2025 nur 32\,\% als Vorreiter der Digitalisierung und
64\,\% als Nachzügler; 53\,\% verorteten Deutschland im Mittelfeld, 22\,\% unter
den Nachzüglern und 5\,\% abgeschlagen. 73\,\% sagten, der deutschen Wirtschaft
seien durch zu langsame Digitalisierung Marktanteile verloren gegangen
\cite{bitkom2025}. Dieser Rückstand ist ein Risiko und eine Chance zugleich. KI
kann die Einstiegshürde für digitale Werkzeuge senken: Aufgaben, für die bisher
Budget, Personal oder Mut fehlten, lassen sich mit wenig Aufwand bearbeiten. Ob
daraus ein Aufholen wird, hängt an der Qualität von Daten, Prozessen und
Verantwortung -- nicht am Modell. Meine Einschätzung ist, dass KI den
Rückstand nicht automatisch schließt; sie macht ihn sichtbar und verlagert die
Aufmerksamkeit dorthin, wo Daten und Zuständigkeiten fehlen.

Daran ist für die Universität wichtig, dass der Wandel nicht nur Berufe trifft,
sondern die Struktur fachlicher Arbeit. In MINT-Fächern verliert die
reine Ausführung an Wert: das routinierte Schreiben von Code, das
Standardverfahren der Datenanalyse, die Wiederholung bekannter
Auswertungsschritte. Wertschöpfung verschiebt sich auf das Formulieren von
Fragen, das Auswählen von Daten und Modellen, das Bewerten von Ergebnissen und
das Übernehmen von Verantwortung. Damit rückt die Arbeit in MINT-Fächern näher
an Praktiken heran, die in den Geisteswissenschaften seit Langem zentral sind:
Interpretation, Kontextualisierung, Quellenkritik und Urteilskraft.

Gebraucht wird damit ein Profil, das ein Problem aufnimmt, eine konkrete Lösung
entwirft, sie mit den verfügbaren Werkzeugen baut und für ihren Betrieb
einsteht. Ob sich dafür der Titel \enquote{Solution Engineer} durchsetzt, ist
offen; der Begriff ist eine analytische Zuschreibung, keine etablierte
Berufsbezeichnung. Er macht sichtbar, dass die Verschiebung zur
Frage die Lösung nicht überflüssig macht. Wer nur fragt und bewertet, aber
nichts baut, bleibt von denen abhängig, die bauen.

Das ist keine Abwertung der MINT-Fächer. Fachliches Wissen bleibt die
Voraussetzung für Urteilskraft; ohne Kenntnis der Materie lässt sich ein
KI-Ergebnis nicht sinnvoll prüfen. Aber die lineare Kopplung von Studium,
Fachkarriere und sicherem Berufsbild lockert sich. Studium wird damit stärker
zu dem, was Geisteswissenschaften immer beansprucht haben: Bildung, nicht nur
Ausbildung für den ersten Beruf. Die Formel \enquote{MINT \emph{mit}
geisteswissenschaftlicher Tiefe} meint daher eine Erweiterung der
Reflexionsfähigkeit der Fächer, keine Nivellierung.

Die Begründung ist bildungstheoretisch, nicht arbeitsmarktlich: Es geht um
Urteilskraft und Verantwortung, nicht um Beschäftigungsfähigkeit. Das der
Arbeitsmarkt davon profitiert, ist ein möglicher Nebeneffekt -- und eine eigene
empirische Frage, die dieses Papier nicht beantwortet.

\subsection{Von der Programmierung zur Verantwortung}

Die Befragung deutet auf veränderte Anforderungen hin; die berichteten
Restrukturierungen belegen zunächst Kostendruck. Routineaufgaben werden
verdrängt. Ich erwarte, dass der Marktwert von der Ausführung zum Verständnis,
zur Gestaltung und zur Verantwortung wandert. Belastbare Arbeitsmarktdaten zum
Ausmaß der Verdrängung fehlen in diesem Papier. Das bedeutet nicht, dass
Programmierung vollständig wertlos wird. Zugleich verändert sich mein
Einstellungsverhalten in Forschungs- und Entwicklungsprojekten.

Im Mai 2026 strich Meta rund 8.000 Stellen im Zuge einer
KI-Restrukturierung \cite{meta}. Im Juli
2026 kündigte Microsoft den Abbau von 4.800 Stellen an \cite{microsoft4800};
die Maßnahme wird mit einer Xbox-Restrukturierung in Verbindung gebracht. Im
Oktober 2026 folgte das Angebot von Abfindungen an rund 60.000 Beschäftigte
\cite{reuters60k}. Im November 2026 weitete Google freiwillige Abfindungen auf
mehrere Länder aus \cite{google}. Das trifft nicht nur
Entwicklerinnen und Entwickler, sondern breite Belegschaften. Die Beispiele sind
kein kausaler Beweis für einen KI-Effekt, sondern ein Indiz für den Kosten- und
Effizienzdruck, in dem KI-Investitionen stattfinden.

Meine Erfahrung aus der Arbeit mit KI-Infrastrukturen ist, dass Expertinnen und
Experten unverzichtbar bleiben, besonders in Projekten mit hohen Kosten-
oder Ethikrisiken. Niemand möchte, dass ein KI-generiertes Flugzeug automatisch
entwickelt und in Produktion gebracht wird. Human-in-the-loop ist
eine Qualitäts- und Aufsichtsanforderung, keine nostalgische Ergänzung:
Ein Mensch muss Ergebnisse prüfen, Annahmen hinterfragen, Risiken bewerten und
die Verantwortung übernehmen. Der EU AI Act verlangt für Hochrisikosysteme
ausdrücklich menschliche Aufsicht (Art.~14) \cite{euaiact}. Für diese Rolle
bildet die Universität Fachleute aus. Nach meiner Einschätzung sind dafür
Promovierte und Fachleute nötig, die Forschung, Lehre und Qualitätssicherung
tragen.
Doch wie werden jene Experten ausgebildet, wenn es keine Stellen als
Junior-Programmierer mehr gibt?

Die Rolle des Solution Engineers lässt sich von der Technik her genauer fassen.
Nach meiner Erfahrung kann KI-natives Rechnen -- die Praxis, Lösungen primär mit
KI-Werkzeugen zu entwickeln -- die Kosten und den Zeitbedarf für konkrete
Anwendungen signifikant senken. Prototypen, Schnittstellen und Auswertungen
können schneller entstehen; was früher ein
Projekt war, kann zur Aufgabe werden. Damit kann der Durchsatz steigen, und die
Engstelle verschiebt sich vom Schreiben zum Entscheiden: Welche Lösung ist die
richtige, welche Daten dürfen verwendet werden, welche Tests fehlen, wer haftet
im Fehlerfall? Für Laien sieht eine KI-Lösung glaubwürdig aus, auch wenn
Sicherheitsaspekte fehlen; beurteilen kann das nur, wer das Feld kennt. Die
Lösung wird billiger, die Beurteilung nicht. Ein Compiler, den jemand mit KI
mitentwirft, braucht weiterhin jemanden, der Architektur und Sicherheit
verantwortet.
Für Produktivsysteme reicht ein funktionierender Prototyp nicht. Es braucht
weiterhin Tests, Monitoring, Fehlerbehandlung, Updates und eine Instanz, die die Verantwortung
trägt.

Die Industrie kennt diese Trennung. In vielen Branchen ist es seit Langem
üblich, die Implementierung von Schnittstellen und ganzen Systemteilen
auszulagern, ohne die Verantwortung für Architektur, Datenschutz, Sicherheit und
Betrieb abzugeben. Outsourcing war eine Arbeitsteilung, keine
Verantwortungsflucht. Für KI gilt dasselbe: Wer eine Lösung mit einem Modell
erzeugt, bleibt für das Produktivsystem verantwortlich. Die Universität sollte
deshalb nicht nur Programmieren lehren, sondern Solution Engineering: Probleme
zuschneiden, Lösungen bauen, Grenzen testen und den Betrieb verantworten.
Programmieren gehört dazu; der Unterschied zur klassischen Softwareentwicklung
liegt in der Verantwortung für den gesamten Lebenszyklus.

Die Analogie zum Berufsbild des studierten Historikers macht das allgemeiner:
Wer stellt einen Historiker ein? Die Frage ist ebenso falsch gestellt wie beim Programmierer.
Gefragt ist nicht ein Durchschnittsfach, sondern die spezifische Fähigkeit, die
damit verknüpft ist: Zusammenhänge zu deuten, Quellen zu prüfen, Kontext
herzustellen und Orientierung zu geben. Meine Einschätzung ist, dass die Menschheit von
Spezialisierung lebt; doch KI verschiebt, welche Spezialisierung knapp ist.

Meine Erfahrung ist, dass Tätigkeiten jenseits der Verwertbarkeit Raum behalten.
Fertige Mahlzeiten sind käuflich; dennoch kochen viele aus Leidenschaft. Ähnlich
verhält es sich mit Wissenschaft, Programmieren oder Geschichte: Ein Teil der
Tätigkeit bleibt, weil er intrinsisch motiviert ist. Wichtig ist die Leidenschaft, 
sie bleibt. 
Ich selbst bin
leidenschaftlicher Programmierer: Ich habe in C/C++ und in Java jeweils
mindestens 100.000 Zeilen geschrieben, aus Freude an Automatisierung und
algorithmischem Denken -- nicht, weil es eine Pflicht war. Diese Freude ist für
mich Beruf und Hobby zugleich.
Bibliotheken nutze ich seit jeher, um Arbeit zu beschleunigen, ebenso
Hochsprachen und nicht nur Assembler. Die KI ermöglicht es mir, diese Arbeit
weiter zu beschleunigen und mich auf das Design von Lösungen zu konzentrieren.
Das verlagert meine Arbeitsweise und bringt auch Erschöpfung mit sich: Die
Designprozesse sind deutlich anstrengender als das Herunterprogrammieren
einfacher Routinen. Ich kann KI als Werkzeug aber deshalb nicht ablehnen, genausowenig wie ich Hochsprachen oder Compiler ablehnen kann.

\begin{kernpunkte}
\small
\begin{itemize}[leftmargin=1.2em,itemsep=0.15em,topsep=0.2em]
  \item \textbf{Muster:} Technologie ersetzt Routinen, erweitert
        Handlungsspielräume und verschiebt Kompetenzen; sie ersetzt aber nicht
        das Urteil.
  \item \textbf{Rückstand:} Nur 32\,\% der Unternehmen sehen sich als digitale
        Vorreiter, 73\,\% sehen Marktanteile verloren; KI kann aufholen, aber
        nur mit Daten, Prozessen und Verantwortung.
  \item \textbf{Verschiebung:} Wertschöpfung wandert von der Ausführung zu
        Fragen, Daten- und Modellwahl, Bewertung und Verantwortung.
  \item \textbf{Rolle:} Solution Engineers bauen konkrete Lösungen mit KI und
        verantworten Produktivsysteme; Outsourcing trennt Arbeit, nicht
        Verantwortung.
  \item \textbf{Grenze:} Beschleunigung verdrängt Routine, ersetzt aber kein
        Fachwissen; Urteilskraft bleibt die Basis.
\end{itemize}
\end{kernpunkte}

\section{Was trotz Automatisierung bleibt}

\subsection{Physische Arbeit und Wirtschaftlichkeit}

Die Automatisierung ist nicht nur eine Frage der technischen Machbarkeit,
sondern auch der Wirtschaftlichkeit, und die Kosten sind ungleich verteilt. Ein
großer Teil der geistigen Arbeit mittleren Niveaus lässt sich heute mit
KI-Werkzeugen zu sehr geringen Grenzkosten erledigen: Ein Text, eine
Zusammenfassung, ein Standardprogramm entstehen in Sekunden. Physische Arbeit zu
automatisieren verlangt dagegen Hardware, Integration, Wartung und Sicherheit;
ihre Automatisierung ist kapitalintensiver und wird nach meiner Einschätzung
länger dauern. Die International Federation of Robotics meldet für 2025 erstmals
fünf Millionen Industrieroboter in Fabriken \cite{ifr}; dennoch entscheidet auch
dort die Wirtschaftlichkeit, nicht die technische Möglichkeit.

Ein Beispiel aus der Praxis, das ich vor allem als Illustration verstehe: In
hoch automatisierten Amazon-Fulfillment-Centern ist der Personalanteil pro
Sendung gesunken, aber die Zentren funktionieren nicht ohne Menschen -- oft weil
menschliche Arbeit für bestimmte Aufgaben flexibler und billiger bleibt.
\footnote{Als Illustration; eine belastbare Quantifizierung des Personalanteils
liegt hier nicht vor.} Das Beispiel zeigt, dass Automatisierung physische Arbeit
nicht automatisch ersetzt. Weil die Automatisierung dort teurer und langsamer
vorankommt, bleibt dieses Feld länger arbeitsintensiv.

Dabei senkt Automatisierung den Bedarf an Können nicht. Ein Werkzeug ist nur
so gut wie die Person, die es führt: Ein Tischler kann mit dem Schnitzmesser
schöne Möbel bauen; mit modernen Maschinen baut er sie schneller und in größeren
Stücken und Serien. Die Maschine ersetzt dabei nicht sein Können, sie hebt es auf
eine andere Stufe: Wer sie bedient, muss Material, Werkzeug, Maß und Risiko
verstehen. Für KI gilt dasselbe. Es braucht Fachleute, die die Werkzeuge
beherrschen -- wie den Handwerker, der seine Maschinen kennt und nicht nur
einschaltet. Wer KI nutzt, muss wissen, was sie leistet, wo sie irrt und wer für
das Ergebnis einsteht.

Industriell gefertigte Möbel sind der Standard; der handgeschnitzte Hocker bleibt
wertvoll, aber er bleibt eine Randerscheinung -- für Menschen, die diese Arbeit
zu schätzen wissen und bezahlen können. Bei geistiger Arbeit zeichnet sich
Ähnliches ab: Was KI in Standardqualität liefert, wird zur Norm; die aufwendig
erarbeitete und geprüfte Fassung behält ihren Wert, aber sie trägt den Markt
nicht allein. Ein Unterschied bleibt: Die Prüfung ist keine Liebhaberei. Wer KI
einsetzt, muss das Ergebnis verantworten, auch wenn es Standardware ist.

Daraus folgt nicht, dass alle einen handwerklichen Beruf ergreifen sollten. Wohl
aber folgt daraus, dass die Universität physische Arbeit nicht als überholte
Restkategorie behandeln darf. Sie bildet auch für Felder aus, in denen physische
Arbeit zentral bleibt (Produktion, Logistik, Pflege und Handwerk), und diese
Felder brauchen wissenschaftliche Bildung in Ingenieurwesen, Arbeitssicherheit,
Ergonomie, Automatisierungsdesign und der Gestaltung der
Mensch-Maschine-Kooperation. Eine Universität, die ihre Zukunft nur an kognitiver
Arbeit ausrichtet, ignoriert die Felder, in denen ihre Absolventen arbeiten,
und die Forschungsfragen, die aus physischer Arbeit entstehen.

\subsection{Gesunder Menschenverstand als Bildungsziel}

Viel wichtiger ist die Fähigkeit, im Großen zu denken und Plausibilität zu
prüfen. Ein Gedankenexperiment: Wenn ein Bonbon im Supermarkt 215 Euro kostet,
stimmt etwas nicht --
nicht weil man den Preis nicht berechnen könnte, sondern weil der gesunde
Menschenverstand Alarm schlägt. Diese Fähigkeit, Größenordnungen, Kosten,
Risiken und Folgen einzuordnen, muss trainiert werden. Sie ist eine
Kernkompetenz wissenschaftlicher Bildung.

Die Herausforderungen sind dabei nicht neu. Ich habe im vorigen Kapitel
beschrieben, wie Werkzeuge Routinen übernehmen und Kompetenzen verschieben. Für
die Bildung entscheidend ist, dass die Werkzeuge die Routine übernehmen, aber
nicht das Verständnis. Auch wenn KI die Matheaufgabe auf Knopfdruck löst, muss
der Mensch verstehen, was er tut; auch wenn KI Texte lesen kann, muss jeder
Mensch lesen lernen -- nicht weil das Lesen technisch schwierig wäre, sondern
weil es ihn befähigt, Zusammenhänge zu erschließen. Diese Grundlagen bleiben
wichtig, auch wenn Werkzeuge sie abnehmen können.

Meine Einschätzung ist, dass KI Neues bringt, aber die alten Fragen bleiben:
Was ist plausibel? Was ist verantwortbar? Was ist der Zweck? Die Universität
sollte sich deshalb nicht auf das Abarbeiten von Routine konzentrieren, das
Werkzeuge ohnehin erledigen. Sie muss
Systemdenken, Schätzungen, Quellenkritik, gesunden Menschenverstand und die
Bereitschaft trainieren, Verantwortung zu übernehmen. Das ist die
Voraussetzung dafür, die neuen Werkzeuge souverän zu nutzen, keine
rückwärtsgewandte Bildung.

\begin{kernpunkte}
\small
\begin{itemize}[leftmargin=1.2em,itemsep=0.15em,topsep=0.2em]
  \item \textbf{Wirtschaftlichkeit:} Automatisierung ersetzt physische Arbeit
        nicht automatisch; Roboter sind teuer, menschliche Arbeit bleibt
        flexibel.
  \item \textbf{Auftrag:} Die Universität darf physische Arbeit nicht als
        Restkategorie behandeln; sie bildet für Produktion, Logistik, Pflege
        und Handwerk aus.
  \item \textbf{Kernkompetenz:} Größenordnungen, Plausibilität, Kosten und
        Risiken einordnen -- gesunder Menschenverstand als Bildungsziel.
  \item \textbf{Kontinuität:} Werkzeuge übernehmen Routinen, aber Verständnis
        und Prüffähigkeit bleiben unverzichtbar.
\end{itemize}
\end{kernpunkte}

\section{Konsequenzen für die Lehre}

Die folgenden Konsequenzen formuliere ich als fachliche Einschätzung. Sie folgen
aus den Befunden und meiner Erfahrung, sind aber keine empirisch getesteten
Wirkungsaussagen.

\subsection{Vom Lösen zum Fragen und zurück}

Wenn KI Antworten erzeugt, wird die Fähigkeit, gute Fragen zu stellen,
kostbarer. Neu ist daran weniger die Anforderung als die Verteilung der Arbeit:
Forschen hieß schon immer, eine Frage zu finden, die sich lohnt, sie in einen
Zusammenhang zu stellen und zu entscheiden, mit welchem Werkzeug sie zu
bearbeiten ist. Einfach geworden ist der Schritt dazwischen, das Ausführen,
Rechnen und Formulieren. Universitäre Lehre muss deshalb stärker auf
Problemformulierung, die Entwicklung von Lösungsansätzen, Modell- und Datenwahl
sowie die Prüfung von Annahmen ausgerichtet werden. Studierende sollen lernen zu
fragen: Was ist hier eigentlich das Problem? Welche Evidenz würde die Frage
beantworten? Welche Daten fehlen? Welche Alternative wäre denkbar? Mit welchen
Ansätzen kann ich das Problem lösen? Das ist fachlich anspruchsvoller als das
Abarbeiten einer vorgegebenen Methode und lässt sich nicht durch allgemeines
Prompt-Training ersetzen.

Zur Fragekompetenz gehört das Ganze, nicht nur der nächste Schritt. Eine gute
Frage bestimmt mit, was als Erfolg gilt, welche Grenzen das System hat, welche
Nebenfolgen eine Antwort hätte und wer sie trägt. Wer nur die gestellte Aufgabe
wie eine Drohne löst, kann nicht beurteilen, ob es die richtige war. Zielklärung,
Zuschnitt und die Abwägung von Aufwand und Ertrag gehören deshalb zur Ausbildung
-- und die Frage, wem das Ergebnis nützt.

Fragen ohne Lösen bleibt abhängig. Problemlösekompetenz verschwindet nicht, sie
verlagert sich: Zerlegung in Teilprobleme, Heuristiken, Modellbildung, Testen,
Iterieren und der produktive Umgang mit Fehlern bleiben menschliche Arbeit, weil
KI Vorschläge macht, aber nicht dafür einsteht, dass sie tragen. Wer nie eine
Methode eingesetzt hat, nie eine Lösung selbst gebaut hat und nie gescheitert
ist, kann auch eine KI-Lösung nicht beurteilen. Die
Universität sollte deshalb weiterhin zum Bauen anleiten -- im Labor, im Projekt,
in der Analyse --, nur mit anderen Werkzeugen und kürzeren Schleifen. Am ehesten
lernt man das in eigenen, offenen Projekten -- in Formen forschenden Lernens, in
denen Frage, Werkzeug und Prüfung zusammenfallen, statt in Übungen, die nur eine
Methode abfragen.

Zur Problemlösekompetenz gehört die Werkzeugwahl. Ein Methodenrepertoire zu
kennen -- Experiment, Messung, Simulation, Statistik, Textarbeit, KI -- und aus
dem Problem zu begründen, welches Werkzeug passt, ist etwas anderes, als ein
Werkzeug zu beherrschen. Dazu gehört zu wissen, wann ein Werkzeug nicht taugt: wo
ein Sprachmodell plausibel falsch liegt, wo eine Stichprobe zu klein ist, wo eine
Messung teurer ist als eine Abschätzung. Und es gehört dazu, die Wahl zu
dokumentieren -- welches Modell, welche Version, welche Annahmen --, damit
Ergebnisse prüfbar bleiben.

Zur Wahl gehört die Rechnung dahinter: Erzeugen ist
billig, Prüfen ist teuer. Ein Ergebnis, das niemand prüfen kann, ist nichts wert,
und ein Werkzeug, das viel Prüfaufwand erzeugt, spart unterm Strich nichts.
Dieselbe KI, die Antworten liefert, kann beim Zuschneiden der Frage als
Gegenrede dienen -- nicht als Autorität, sondern als Instanz, an der man den
Entwurf schärft.

Werkzeuge sind dabei nicht neutral. Sie machen bestimmte Fragen bearbeitbar und
andere unsichtbar: Wer ein Sprachmodell fragt, stellt die Frage anders als
jemand, der eine Stichprobe zieht. Die Gefahr ist nicht nur die falsche Antwort,
sondern die angepasste Frage -- dass man fragt, was das Werkzeug gut kann, und
nicht, was das Problem verlangt. Werkzeugkritik gehört deshalb zur
Fragekompetenz, nicht nur zur Technikfolgenabschätzung.

Ein Einwand liegt nahe: Wenn KI selbst Fragen generieren kann, wird dann das
Fragen nicht ebenfalls billig? Meine Einschätzung: Das Formulieren ja, das
Auswählen nein. Zu entscheiden, welche Frage den Aufwand lohnt, welche man
verwirft und welche man weiterverfolgt, bleibt fachlich gebunden und setzt
Fachwissen voraus. Gute Fragen entstehen aus der Kenntnis eines Feldes, nicht
aus einer Technik.

\subsection{Kritisches Denken und epistemische Sorgfalt}

Die in der Einleitung bestimmte Praxis des kritischen Denkens wird durch KI
nicht obsolet; sie wird zentral: Annahmen prüfen, Evidenz gewichten,
Alternativen erwägen und die eigenen Schlüsse revidieren. Der
Wissenschaftsrat macht intellektuelle Souveränität zum Leitbild der
Hochschulbildung in Zeiten generativer KI \cite{wissenschaftsrat}. KI-Ausgaben
sind plausibel, aber nicht automatisch wahr. Studierende müssen
lernen, Quellen zu prüfen, Ergebnisse zu triangulieren, Unsicherheiten zu
benennen und die Grenzen von Modellen zu erkennen. Dazu gehören
Datenkompetenz, Statistik, Quellenkritik und ein Verständnis dafür, wie
Modelle trainiert werden und wo sie systematisch scheitern. Der Satz
\enquote{Ein KI-Output ist ein Vorschlag, kein Beweis} sollte zum
Grundbestand akademischer Bildung gehören.

Zur selben Haltung gehört, KI nicht pauschal auszuschließen. Eine gebildete
Person schließt keine Wissensquelle und keine fremde Meinung aus; sie hört sie
an und prüft sie. Wer KI aus Prinzip meidet, verwechselt Urteilskraft mit
Enthaltsamkeit. Fruchtbar wird sie als Sparringspartner für die kritische
Diskussion: Einwände gegen die eigene Position sammeln, Gegenargumente
vorwegnehmen, den Entwurf auf Schwachstellen abklopfen, eine Verteidigung
proben. Der Nutzen hängt allerdings an der eigenen Rolle. Man muss widersprechen,
nachfragen und die Gegenrede auf ihre Substanz prüfen; Sprachmodelle neigen
dazu, dem Gegenüber recht zu geben, und ein Partner, der nur bestätigt, trainiert
nichts. Auch trägt ein Modell keine Verantwortung und hat kein Interesse am
Ausgang. Es ergänzt die kritische Kollegin, es ersetzt sie nicht.

\subsection{KI als Gegenstand und Medium der Lehre}

KI-Kompetenz ist keine Zusatzqualifikation für einige wenige. Sie braucht ein
gemeinsames Fundament und eine fachliche Einbettung. Das Fundament umfasst
technische Grundlagen, Datenkompetenz, Datenschutz, Urheberrecht, Bias,
Autonomie und die gesellschaftlichen Folgen der Nutzung. Die fachliche
Einbettung bearbeitet diese Fragen am Gegenstand des jeweiligen Fachs. Ein
separates Werkzeugtraining reicht ebenso wenig wie die Hoffnung, jede
Fachdidaktik werde die nötigen Grundlagen nebenbei vermitteln. Studierende der
Medizin, der Geschichte, der Informatik oder der Physik brauchen
unterschiedliche Zugänge, aber alle brauchen die Fähigkeit, KI-Ausgaben zu
bewerten und Verantwortung für ihre Verwendung zu übernehmen. Ein Verbot ist
die falsche Antwort: Es verlagert die Nutzung ins Verborgene und nimmt der
Lehre die Möglichkeit, den Umgang zu formen. Richtig ist, KI systematisch zu
lehren, sie dort zuzulassen, wo sie das Lernen unterstützt, und sie als
kritischen Reflexionspartner zu nutzen -- nachdem die Grundlage des
Verständnisses aufgebaut ist. Internationale Rahmenwerke wie das der UNESCO
strukturieren diese Kompetenzen in eine menschzentrierte Haltung, KI-Ethik,
KI-Techniken und -Anwendungen sowie KI-Systemdesign \cite{unesco}.

Barrierefreiheit ist auch ein Beschaffungskriterium: KI-Medien, die Studierende
nicht nutzen können, sind keine neutrale Infrastruktur.

\subsection{Learning Outcomes und Constructive Alignment}

Learning Outcomes -- im Deutschen oft als Lernziele übersetzt -- beschreiben,
was Studierende wissen und können sollen, nicht, in welchem Format sie es
zeigen. Der englische Begriff bleibt im Folgenden, weil er in der
Hochschuldidaktik etabliert ist. Das klingt selbstverständlich, ist aber der
entscheidende Unterschied: Ein Learning Outcome ist nicht \enquote{eine
90-minütige Klausur schreiben}, sondern \enquote{eine Quelle analysieren und
eine Interpretation begründen}. Das Format ist das Wie; das Learning Outcome ist
das Was.

Constructive Alignment verbindet drei Elemente: die intendierten Learning
Outcomes, die Lehr- und Lernaktivitäten und die Prüfungsaufgaben. Die drei
müssen zusammenpassen, damit Prüfungen tatsächlich das messen, was gelehrt
wurde \cite{biggs}. Bologna hat diese Logik populär gemacht: weg von Inputs und
Kontaktstunden, hin zu Outcomes, ECTS-Workload und Qualifikationsrahmen. In der
Praxis wurde daraus aber oft eine Compliance-Übung: Alignment-Matrizen,
Modulbeschreibungen, Akkreditierung. Das kann nützlich sein, verfehlt aber den
Kern, wenn das Prüfungsformat zum Learning Outcome umdefiniert wird.

Constructive Alignment ist deshalb kein Checklistenverfahren, sondern eine
Designfrage: Welche Evidenz brauche ich, um zu sehen, dass jemand die Kompetenz
tatsächlich erworben hat? Und welche Formate liefern diese Evidenz, ohne andere,
sachfremde Fähigkeiten mitzumessen?

Ein Designbeispiel, nicht empirisch geprüft: In einem Mastermodul zu
integrierten Forschungsumgebungen lautet das Learning Outcome: Studierende
können einen datenbasierten Workflow so dokumentieren, dass eine dritte Person
ihn ohne Rückfragen reproduziert. Die Lernaktivität ist die Arbeit in einer
integrierten Umgebung mit Datenpipeline und Dokumentation. Die Prüfung besteht
aus einem Reproduktionsaudit durch eine andere Person, einem kurzen
Reflexionsbericht und einer Verteidigung. Bewertet werden Reproduzierbarkeit,
Dokumentation der Annahmen, Fehleranalyse und Reflexion der Grenzen. Feedback
gibt es nach dem Audit und vor der Verteidigung, damit Studierende die Differenz
zwischen intendierter und tatsächlicher Reproduzierbarkeit bearbeiten können.
Dasselbe Outcome ließe sich auch in einer schriftlichen Analyse oder einer
mündlichen Prüfung zeigen; das Format ist der Evidenzweg, nicht das Learning
Outcome.

\subsection{Produkt und Prozess: Prüfen mit mehreren Evidenzwegen}

Prüfungen, die nur das fertige Produkt bewerten, werden durch KI teilweise
entwertet. Die Antwort darf nicht in flächendeckender Überwachung bestehen. Sie
muss den Prozess stärker gewichten: Entwürfe, Zwischenstände, mündliche
Verteidigung, reflexive Portfolios, Projektarbeit und die Begründung von
Entscheidungen. Produkt und Prozess sind dabei keine Gegensätze. Ein Artefakt
überzeugt nur, wenn seine Entstehung und Begründung nachvollziehbar sind. Gute
Prüfungen werden damit nicht \enquote{KI-fest}, sondern \enquote{KI-reflektiert}:
Sie machen sichtbar, ob Studierende verstehen, was sie tun, warum sie es tun und
wo die Grenzen ihres Vorgehens liegen. Ein Kriterium ist der Transfer: Kompetenz
zeigt sich an Aufgaben, die nicht dem Muster der Übung folgen. Wer nur
wiederholt, was in der Veranstaltung geübt wurde, hat die Frage nicht gelernt,
sondern die Antwort.

Zugleich erzeugt jedes Prüfungsformat Barrieren. Zeitdruck, mündliche
Präsentationen, Schreiben am Bildschirm, Laborpraxis, Gruppenarbeit oder
Kameraüberwachung können Menschen mit körperlichen, sensorischen, chronischen
oder psychischen Beeinträchtigungen benachteiligen. Auch Pflegeverantwortung,
Sprachbarrieren und Prüfungsangst erzeugen Barrieren. Dann wird nicht die
Kompetenz gemessen, sondern die Fähigkeit, sich an ein bestimmtes Format
anzupassen -- konstruktirrelevante Varianz. Nachteilsausgleich verändert
deshalb das Wie, nicht das Was: Er senkt keine Standards, er entfernt
sachfremde Barrieren \cite{unbrk}. Das Verfahren muss an der jeweiligen
Hochschule geregelt sein: Antrag, Frist, Nachweis, Zuständigkeit und
Dokumentation. Standardalternativen sollten vorab definiert sein, damit nicht
jede betroffene Person einzeln verhandeln muss. Vertraulichkeit ist zu sichern;
Prüfungsordnung und Landesrecht rahmen das Verfahren. Pauschalierte
Nachteilsausgleiche können Planbarkeit schaffen, dürfen aber nicht als
Einheitslösung missverstanden werden. Entscheidend ist,
dass die Prüfung dieselbe Kompetenz misst und nicht die Fähigkeit, ein
bestimmtes Format zu bedienen.

Hier entscheidet sich die Konstruktvalidität. Bei
manchen Outcomes ist die Performanz selbst das Learning Outcome -- eine
Operation, ein Laborexperiment, ein Beratungsgespräch. Dann gehört das Wie zum
Was. Bei vielen
kognitiven Outcomes ist das Format dagegen austauschbar: Wer eine Quelle
analysieren kann, kann das möglicherweise schriftlich, mündlich oder in einem
Projekt zeigen. Das ist eine fachlich zu prüfende Annahme, kein Automatismus.
Für Urteilskraft selbst gilt dasselbe: Sie lässt sich nur über Performanzspuren
prüfen -- Begründungen, verworfene Alternativen, Fehleranalysen -- und bleibt
konstruktvalide umstritten. Lernerfolg ist damit nicht direkt messbar, sondern
nur indirekt erschließbar.
Hochschulen sollten mehrere Zugänge anbieten, klare
Kriterien kommunizieren, assistive Technologien und flexible Zeit zulassen und
Überwachung nicht zum Default machen. Barrierefreiheit ist ein Designprinzip, kein nachträglicher
Nachteilsausgleich.

Mehrwege-Evidenz ist nicht kostenneutral. Mehr Prüfungsformen bedeuten mehr
Organisation, mehr Bewertungsaufwand und höhere Anforderungen an die
Vergleichbarkeit. Prüfungsrecht, Dokumentation, Rechtsschutz,
Beurteilerübereinstimmung, Kalibrierung und Personal müssen mitgedacht werden.
Ein Papier über Urteilskraft sollte nicht so tun, als ließen sich diese Kosten
durch ein neues Prüfungsformat wegdefinieren.

Für KI heißt das: Prozess- und Verteidigungsformate können valider sein als
reine Produktprüfungen, aber sie müssen selbst barrierefrei gestaltet werden.
Sonst ersetzt man ein KI-Problem durch ein Zugangsproblem.

\subsection{Fachgrenzen und allgemeine Bildung}

Die Trennung zwischen MINT und Geisteswissenschaften wird poröser, ohne
aufgelöst zu werden. Allgemeine Bildung heißt in diesem Zusammenhang die Fähigkeit, Fachwissen in
größere Zusammenhänge einzuordnen -- nicht Beliebigkeit. Dazu gehören Schreiben und Argumentieren ebenso wie Statistik,
Wissenschaftsgeschichte und Ethik.

\subsection{Lehrende und Lehrkultur}

Die notwendige Veränderung ist nicht allein eine Aufgabe einzelner
Lehrender. Sie braucht Zeit, Weiterbildung, didaktische Unterstützung und
Anerkennung. Coaching, Prozessbegleitung und die Bewertung von Portfolios sind
neue Aufgaben. Sie brauchen Qualifikation, Zeit und Anrechnung auf das
Lehrdeputat; sonst entsteht eine unsichtbare Zusatzbelastung, die Qualität und
Teilhabe gefährdet. Lehrende müssen KI in ihren Fächern erproben können, ohne
dass jede Innovation als individuelles Engagement organisiert wird. Dafür braucht es
eine Lehrkultur, die Experimente zulässt, Fehler als Lernchance versteht und
didaktische Innovation sichtbar macht.

Tabelle~\ref{tab:verschiebungen} fasst die zentralen Verschiebungen zusammen.

\begin{table}[htbp]
\centering
\small
\begin{tabular}{>{\raggedright\arraybackslash}p{3.1cm}>{\raggedright\arraybackslash}p{5.2cm}>{\raggedright\arraybackslash}p{5.4cm}}
\toprule
\textbf{Dimension} & \textbf{Bisher} & \textbf{Künftig}\\
\midrule
Learning Outcomes & Stoffbeherrschung & Frage- und Problemlösekompetenz, Urteilskraft\\
Prüfung & Fertiges Produkt & Produkt und Prozess, \mbox{mehrere Evidenzwege}\\
Zugang & Einheitsformat & Barrierefreie Vielfalt\\
Curriculum & Separates KI-Modul & Gemeinsames Fundament plus \mbox{fachliche Einbettung}\\
Fächer & Getrennte Zuständigkeiten & Integrierte Perspektiven\\
Lehrende & Wissensvermittlung & Lernbegleitung und Feedback\\
Governance & Individuelle Praxis & Institutionelle Regeln\\
\bottomrule
\end{tabular}
\caption{Verschiebungen in der universitären Lehre}
\label{tab:verschiebungen}
\end{table}
\FloatBarrier

\begin{kernpunkte}
\small
\begin{itemize}[leftmargin=1.2em,itemsep=0.15em,topsep=0.2em]
  \item \textbf{Fragen und lösen:} Problemformulierung, Modell-, Daten- und
        Werkzeugwahl, Problemlösekompetenz, Prüfung von Annahmen.
  \item \textbf{Epistemische Sorgfalt:} Ein KI-Output ist ein Vorschlag, kein
        Beweis; Quellen prüfen, triangulieren, Grenzen erkennen -- und KI als
        Gegenrede nutzen, nicht als Autorität.
  \item \textbf{Alignment:} Learning Outcomes beschreiben das Was,
        Prüfungsformate nur das Wie.
  \item \textbf{Prüfen und Lehren:} Produkt und Prozess verbinden, mehrere
        Evidenzwege barrierefrei gestalten, Transfer prüfen, Lehrende entlasten.
\end{itemize}
\end{kernpunkte}

\section{Hochschule als Institution}

Die folgenden Abschnitte wechseln die Perspektive: von der Lehrpraxis
zur Hochschule als Organisation.

\subsection{Hochschulen als Organisationen im Wandel}

Die empirische Lage zeigt eine Lücke zwischen Nutzung und institutioneller
Antwort. Laut CHE nutzten im Wintersemester 2025/26 47\,\% der befragten
Studierenden der Wirtschafts- und Rechtswissenschaften KI täglich und vier von
fünf mindestens wöchentlich; die Befragung umfasst 28.584 Studierende an 194
deutschen und acht österreichischen Hochschulen \cite{che}. Gleichzeitig
bewerten die Studierenden die Angebote ihrer Hochschulen zum Erwerb von
KI-Kompetenzen im Durchschnitt nur mit 3,3 von
5 Sternen; 70\,\% wünschen sich klare Regeln für den ethischen Umgang und den
Schutz persönlicher Daten \cite{che}. Für diese Fächergruppe ist KI kein
Randphänomen, sondern Alltag.

Der HFD KI Monitor 2025 ergänzt diese Studierendensicht um die institutionelle
Perspektive. Befragt wurden hochschuldidaktische Einrichtungen an öffentlichen
Universitäten und HAW (n = 93, Rücklauf 54\,\%). 15\,\% der befragten
Einrichtungen berichten von einer KI-Strategie ihrer Hochschule; weitere
50\,\% bereiten eine vor. 97\,\% befassen sich mit KI
in Prüfungen, aber nur 43\,\% berichten von einer angepassten Prüfungsordnung;
96\,\% bieten Workshops für Lehrende an; 77\,\% befassen sich mit
datenschutzkonformen Zugängen zu KI-Werkzeugen.
Ressourcenverbrauch und Nachhaltigkeit werden an knapp der Hälfte der
Einrichtungen diskutiert; nur 10\,\% berichten, dass die Kompensation der
KI-Umweltauswirkungen auf der strategischen Agenda steht. Studierende werden selten
in strategische Entscheidungen einbezogen \cite{hfd}. Die Befragung bildet die
Perspektive hochschuldidaktischer Supporteinrichtungen ab; sie ist kein
repräsentatives Bild aller Hochschulen.

Der Wissenschaftsrat ergänzt diese institutionelle Sicht um eine langfristige
Perspektive: In \emph{Wissenschaft in Deutschland -- Perspektiven bis 2040}
beschreibt er KI als Basistechnologie, die Kompetenzprofile, Infrastruktur und
Aufgabenzuschnitte verändert. Eines seiner Szenarien -- \emph{Die
instrumentalisierte Wissenschaft} -- warnt vor einer von Tech-Konzernen
dominierten Wissenschaft, in der Effizienz an Personalabbau gemessen wird. Für
die Lehre skizziert der Bericht, das Verhältnis von KI-gestütztem Selbstlernen
und persönlicher Betreuung neu auszutarieren und künftige Lehr-Lern-Modelle an
Lerngruppen und persönlicher Betreuung zu verankern \cite{wissenschaftsrat2040}.
Die Europäische Kommission rahmt dieselbe Aufgabe im Aktionsplan für den
KI-Kontinent: Europa müsse bei Recheninfrastruktur, Daten, KI-Kompetenzen und
Modellentwicklung aufholen, um im globalen Wettlauf zu bestehen. Die EU sieht
im einheitlichen Regelwerk des Binnenmarkts, einschließlich der KI-Verordnung,
einen Wettbewerbsvorteil \cite{aicontinent}.

Für Hochschulen folgt daraus eine organisatorische Aufgabe. Es reicht nicht,
eine Lizenz für einen Chatbot bereitzustellen. Curricula, Prüfungsordnungen,
Weiterbildung der Lehrenden, Datenschutz, Urheberrecht und technische
Infrastruktur müssen zusammenpassen. Für Prüfungen ist der rechtliche Rahmen
enger, als die Debatte meist annimmt: Die KI-Verordnung führt Systeme, die
Lernergebnisse bewerten, in Anhang~III als hochriskant \cite{euaiact}, und die
Datenschutz-Grundverordnung (DSGVO) zieht automatisierten Einzelentscheidungen
enge Grenzen (Art.~22). Die Einordnung ist
im Einzelfall zu prüfen und gehört in die Prüfungsordnung, nicht in eine
Fußnote. Die Hochschule wird damit selbst zur lernenden Organisation: Sie muss
Experimente ermöglichen, Qualität sichern und Regeln entwickeln, ohne Innovation
abzuwürgen.

Zur organisatorischen Aufgabe gehört die technologische Souveränität.
Gemeint ist nicht Autarkie, sondern die Fähigkeit, KI-Dienste zu verstehen,
selbst zu betreiben, anzupassen und notfalls zu ersetzen.
Eine Hochschule, die KI nur als Lizenzprodukt einkauft und die Technologie weder
versteht noch mitgestaltet, bleibt Nutzerin einer fremden Roadmap: Sie
entscheidet weder über Preise noch über Datenflüsse, Modellwechsel oder das Ende
eines Dienstes.
Souverän wird sie erst, wenn sie sich nicht auf die Rolle der Kundin
beschränkt -- eigene Werkzeuge auf dem verfügbaren Technologiestack baut,
Schnittstellen und Standards mitprägt und mit Anbietern oder Verbünden gemeinsam
entwickelt, statt nur zu konsumieren. Wer die Werkzeuge selbst betreiben,
anpassen und prüfen kann, kann sie auch abbestellen; das ist der praktische
Test der Unabhängigkeit.

Dafür braucht es Partner, an denen Kompetenz wächst. Ein KI-Servicezentrum wie
KISSKI stellt nicht nur Rechenzeit und offene Schnittstellen bereit, sondern
befähigt Hochschulen, die Werkzeuge selbst zu betreiben, anzupassen und zu
bewerten -- eine Ertüchtigung, die nicht abhängig macht, sondern zu eigenen
Entscheidungen in die Lage versetzt. Die Wahl der Werkzeuge bleibt dabei keine
reine Beschaffungsfrage: Lizenzen, Abhängigkeiten von Anbietern, Datenschutz und
Energieverbrauch binden die Hochschule länger als die nächste Modellgeneration.

\subsection{Anpassung als gemeinsame Aufgabe}

Niemand muss die Ängste, die der Wandel auslöst, allein tragen; ich bin
überzeugt, dass wir uns anpassen können. Anpassung ist aber keine
Selbstverständlichkeit: Sie geschieht nicht von allein
und nicht für alle gleich. Wird sie nicht aktiv gestaltet, verteilen sich die
Lasten ungleich, und diejenigen mit den geringsten Ressourcen tragen sie zuerst.
Eine Hochschule, die nur Regeln erlässt, ohne den Austausch zu organisieren,
überlässt die Anpassung dem Einzelnen. Deshalb braucht es Orte, an denen
Informationen und Erfahrungen geteilt werden, sowie Veranstaltungen, die das
Thema in die Institution tragen. Anpassung wird damit zu einer
Gestaltungsaufgabe: Sie braucht Regeln, Ressourcen und Gelegenheiten, über
Ängste, Erwartungen und Erfahrungen zu sprechen.

Ein Code of Conduct ist dafür das passende Format: Er beschreibt für Studierende,
warum und wie sie lernen, und für Lehrende, wie sie lehren und unterstützen. Er
ist keine Verbotsliste, sondern eine Verständigung über Erwartungen; Transparenz
ist dafür die Voraussetzung. Erwartungen werden benannt, nicht vorausgesetzt,
und eine Ordnung regelt Offenlegung und Folgen.

\subsection{Kritische Einwände}

Die institutionelle Perspektive wäre unvollständig ohne die kritischen Stimmen.
In einem viel beachteten Essay argumentiert Ronald Purser, dass KI an
Hochschulen nicht nur ein pädagogisches Werkzeug ist, sondern Teil einer
Ökonomisierung: Partnerschaften mit KI-Anbietern können mit Budgetkürzungen,
Stellenabbau und der Umdeutung von Lehre als Effizienzproblem einhergehen;
Studierende würden zu Testpersonen, Lehrende zu Vollstreckern einer
Rationalisierung \cite{purser}. Dieser Einwand ist ernst zu nehmen, weil er die
Machtfrage stellt: Wer profitiert von der Integration, und wer trägt die Kosten?

Ein zweiter Einwand betrifft die Prüfungspraxis. Die klassische
Plagiatserkennung greift bei KI-Texten zu kurz: Sie sucht nach Übereinstimmungen
mit Quellen, nicht nach fehlendem Verständnis. Für KI-generierte
Texte ist sie damit als Qualitätssicherungsinstrument ungeeignet;
Quellenplagiate kann sie weiterhin aufdecken. KI-Detektoren sollen diese
Lücke schließen, sind aber keine verlässliche Lösung. Eine systematische Testung von
zwölf öffentlichen und zwei kommerziellen Detektoren -- darunter Turnitin und
PlagiarismCheck -- kommt zu dem Ergebnis, dass die Werkzeuge weder genau noch
zuverlässig sind; sie klassifizieren KI-Texte eher als menschlich, und
Verschleierungstechniken verschlechtern die Erkennung weiter \cite{weberwulff}.
Eine Studie in \emph{Patterns} zeigt zudem, dass GPT-Detektoren
nicht-muttersprachliche Autorinnen und Autoren systematisch benachteiligen \cite{liang}.
Statt Prüfungen abzuschaffen, sollte man sie so gestalten, dass Verstehen,
Prozess und Verteidigung sichtbar werden -- also genau die Formate, die dieses
Papier empfiehlt.

Ein dritter Einwand richtet sich gegen die Universität selbst. Ian Richardson
argumentiert, es sei eine schwache Verteidigung, KI für den Verlust kritischen
Denkens verantwortlich zu machen, wenn Hochschulen seit Jahren einer
belastbaren Messung dieses Denkens ausweichen \cite{richardson}. Die Universität dürfe
Urteilskraft nicht nur beschwören, sondern müsse sie lehren und prüfen. Dieser
Einwand trifft den Kern dieses Papiers: Die Forderung nach Urteilskraft ist nur
glaubwürdig, wenn sie sich in Curricula, Prüfungen und Lehrpraxis niederschlägt.

\begin{kernpunkte}
\small
\begin{itemize}[leftmargin=1.2em,itemsep=0.15em,topsep=0.2em]
  \item \textbf{Lücke:} KI ist in den befragten Fächern Alltag; nur 15\,\% der
        Einrichtungen haben eine Strategie, 43\,\% eine angepasste
        Prüfungsordnung.
  \item \textbf{Aufgabe:} Die Hochschule wird lernende Organisation; eine
        Chatbot-Lizenz reicht nicht.
  \item \textbf{Technologische Souveränität:} Werkzeuge selbst betreiben und
        mitgestalten, Kompetenz mit Partnern wie KISSKI aufbauen.
  \item \textbf{Teilhabe:} Anpassung braucht Regeln, Ressourcen und Austausch,
        sonst tragen die Schwächsten die Last.
  \item \textbf{Einwände:} Ökonomisierung, unzuverlässige Detektoren und die
        Pflicht, Urteilskraft tatsächlich zu lehren und zu prüfen.
\end{itemize}
\end{kernpunkte}

\section{Integrated Science Environments und die Veränderung des Computers}

Die folgende Skizze ist ein Konzept, keine empirische Bestandsaufnahme. Die
Veränderung des Computers lässt sich mit einer popkulturellen Referenz
verdeutlichen: In \emph{Star Trek} genügt der Satz \enquote{Computer,
analysiere Probe X}, und das System führt die Analyse aus. Der Computer kennt
Daten, Geräte, Modelle und Workflow; die Ärztin oder der Wissenschaftler muss
nicht erklären, wie die Analyse technisch abläuft. Das ist keine exakte
Prognose, aber eine gute Beschreibung der Richtung: Die Schnittstelle wird
natürlicher, die Umgebung integrierter, und die Aufmerksamkeit verschiebt sich
vom \emph{Wie} zum \emph{Was}.

Das Labor-Notebook wird in dieser Perspektive zur integrierten Umgebung. Es
verbindet Daten, Geräte, Modelle, Rechenressourcen und Dokumentation in einem
Workflow. Die Wissenschaftlerin formuliert die Frage, wählt die Methode und
bewertet das Ergebnis; die Umgebung übernimmt die Übergaben, die
Reproduzierbarkeit und die Nachvollziehbarkeit. \emph{Integrated Science
Environments} sind damit mehr als effizientere Software: Sie verändern die
arbeitsteilige Struktur von Forschung.

Für die Lehre hat das eine klare Konsequenz: Studierende sollten in
integrierten Umgebungen arbeiten, nicht nur in isolierten Einzelwerkzeugen.
Sie müssen lernen, Datenflüsse zu verstehen, Annahmen zu dokumentieren und
Ergebnisse reproduzierbar zu machen. Gleichzeitig darf die integrierte
Umgebung nicht zur Blackbox werden. Wer nur den Knopf drückt, hat nicht
verstanden, was passiert. Die Universität muss daher beides vermitteln:
die produktive Nutzung integrierter Systeme und die Fähigkeit, ihre
Voraussetzungen, Grenzen und Fehlerquellen zu erkennen.

\subsection{Arbeitsteilung in der Forschungsgruppe}

Die Frage, was an KI delegiert werden kann, wird oft als Frage nach Routine und
Nicht-Routine gestellt. Für die Forschung greift diese Trennung zu kurz.
Delegierbar sind eine Reihe konkreter Tätigkeiten: die Literaturrecherche und
ihre Synthese, das Schreiben von Auswertungscode, die Aufbereitung von Daten,
Standardverfahren der Statistik, Erstentwürfe von Texten und Protokollen. In
diesen Aufgaben ist KI schnell und wird schneller. Die Grenze verläuft jedoch
nicht zwischen diesen Aufgaben und den \enquote{höheren} Fragen, sondern mitten
durch das Experimentaldesign.

Ein Experimentaldesign entsteht im Gespräch: Welche Annahmen sind tragfähig?
Welche Störgröße wird kontrolliert, welche bleibt offen? Welche Messgröße
bildet die Frage ab, welche Alternative wäre billiger? Diese Diskussion war in
der Vergangenheit ein Ort, an dem Professorinnen und Professoren, Postdocs und
Doktorandinnen und Doktoranden gemeinsam Urteilskraft ausgebildet haben -- als
Kern der wissenschaftlichen Ausbildung, nicht als Nebeneffekt. Wenn ein Modell
Designvorschläge erzeugt, verschiebt sich die Rolle der Beteiligten:
Professorinnen und
Professoren entwerfen seltener mit und prüfen häufiger nach; Postdocs
begutachten; Doktorandinnen und Doktoranden sehen weniger von dem Prozess, an
dem sie lernen sollen. Krenn beschreibt die
Zuspitzung: KI entwirft Experimente, deren Ergebnisse sich prüfen lassen, deren
Wirkungsweise aber niemand mehr versteht \cite{krenn}. Das ist kein fernes
Szenario, sondern die Fortsetzung einer Delegation, die beim Code beginnt und
beim Design endet.

Die Entlastung ist real. Sie hat aber einen Preis, den dieses Papier benennen
muss, weil es Urteilskraft zu seinem Bildungsziel macht. Urteilskraft entsteht
durch eigenes Entwerfen, Prüfen und Scheitern, nicht durch das Nachvollziehen
fertiger Vorschläge. Wer nie ein Design verantwortet hat, kann ein
KI-generiertes Design nur auf Plausibilität prüfen. Die Gutachterrolle, die ich
Promovierenden und Postdocs in der Prognose zuschreibe, setzt genau die
Erfahrung voraus, die durch Delegation wegzufallen droht. Human-in-the-loop
bleibt dann eine Formalie: Der Mensch ist im Prozess, aber nicht mehr in der
Sache. Meine Einschätzung ist, dass dies der wichtigste Zielkonflikt der
nächsten Jahre ist -- wichtiger als die Frage, welches Werkzeug eine Hochschule
lizenziert.

Institutionell folgt daraus ein Kriterium, das nach der Begründungskette fragt,
nicht nach der delegierten Menge. Delegation ist nur dann Entlastung,
wenn die Frage, die Annahmen, die Alternativen und die Verantwortung im Haus
bleiben. Für die Qualifikation bedeutet das, Promotions- und
Postdoc-Strukturen anders zuzuschneiden: eigene Designentscheidungen
dokumentieren, KI-Vorschläge begründet verwerfen und Fehleranalysen verteidigen.
Die Anreizstruktur arbeitet dem entgegen. Berufungen, Drittmittel und
Publikationszahlen belohnen Output, nicht Urteil; eine Gruppe, die mehr
delegiert, publiziert mehr und bildet möglicherweise weniger aus. Ohne
Gegensteuerung entsteht eine produktive Forschung, der die nächste Generation
der Gutachter fehlt.

\subsection{KI als Forschungspartner in der Mathematik}

Die Entwicklung ist bereits sichtbar. Im September 2026 meldete OpenAI einen
Beitrag zum Navier-Stokes-Millenniumproblem; ein Fachbeitrag ordnete das
Ergebnis anschließend ein und zeigte, dass es sich nicht ohne Weiteres
verallgemeinern lässt \cite{spektrum}. Im Oktober 2026 berichtete OpenAI, ein
internes Modell habe die Exponential Time Hypothesis widerlegt, eine
jahrzehntealte Annahme der theoretischen Informatik \cite{newscientist}. Im
selben Monat veröffentlichte OpenAI nach eigenen Angaben 722 Manuskripte aus 372
Ergebnisfamilien; 235 Familien verweisen auf Lean, 162 Arbeiten haben ein
formalisiertes Hauptergebnis, aber keine Arbeit ist peer-reviewed
\cite{openaimath}. Am 20. November 2026 meldete der Anthropic-Mathematiker
Levent Alpöge, er habe mit dem Modell Claude einen Beweis der Riemannschen
Hypothese gefunden \cite{riemann}. Unabhängige Prüfer bestätigten wenige Tage
später die Lean-Formalisierung; die ausformulierte Fassung und die Anerkennung
nach den Regeln des Clay-Instituts stehen noch aus \cite{riemannpruefung}.

Die Veröffentlichung der Manuskripte löste nicht nur eine Debatte um
Urheberrechte aus, sondern
auch existenzielle Sorgen: Nachwuchswissenschaftlerinnen und
Nachwuchswissenschaftler berichten, dass Publikationsleistung als
Bewerbungskriterium an Wert verliert, wenn Antworten auf Knopfdruck verfügbar
sind; zugleich wächst die Sorge vor der Abhängigkeit von wenigen Anbietern
\cite{tazmath}. Über tausend Mathematikerinnen und Mathematiker sind der
Association for Human Mathematics beigetreten, deren Mitglieder sich
verpflichten, nicht mit KI-Unternehmen zusammenzuarbeiten und keine KI-Texte zu
erstellen \cite{tazmath}.

Diese Beispiele zeigen beides: KI kann eigenständig Beiträge liefern, die von
Fachleuten geprüft werden müssen; und die Geschwindigkeit der Produktion
übersteigt die Geschwindigkeit der wissenschaftlichen Qualitätssicherung. Für
die Lehre folgt daraus, dass Studierende nicht nur Ergebnisse reproduzieren,
sondern Beweise prüfen, formale Verifikation einordnen und die Grenzen von
Modellen erkennen müssen. Der Forschungspartner KI ersetzt die wissenschaftliche
Gemeinschaft nicht -- er verändert ihre Arbeitsteilung.

\begin{kernpunkte}
\small
\begin{itemize}[leftmargin=1.2em,itemsep=0.15em,topsep=0.2em]
  \item \textbf{Richtung:} Der Computer wird zur integrierten Umgebung; die
        Aufmerksamkeit verschiebt sich vom Wie zum Was.
  \item \textbf{Delegation:} Recherche, Code, Daten und Erstentwürfe sind
        delegierbar; die Grenze verläuft mitten durch das Experimentaldesign.
  \item \textbf{Qualifikation:} Urteilskraft entsteht durch eigenes Entwerfen
        und Prüfen; sonst wird Human-in-the-loop zur Formalie.
  \item \textbf{Forschungspartner:} KI verändert die Arbeitsteilung, ersetzt die
        Gemeinschaft nicht; die Produktionsgeschwindigkeit übersteigt die
        Qualitätssicherung.
\end{itemize}
\end{kernpunkte}

\section{Nachhaltigkeit}

Nachhaltigkeit ist mehr als eine Energiebilanz. Sie umfasst ökologische
Ressourcen, ökonomische Tragfähigkeit und soziale Teilhabe. Für KI bedeutet das:
Es reicht nicht, den Stromverbrauch eines Rechenzentrums zu messen; entscheidend
ist, welche Leistung mit welchen Ressourcen erbracht wird, wer davon profitiert
und welche Effekte das System insgesamt erzeugt.

\subsection{Der Vergleich mit dem Menschen}

Der Primärenergieverbrauch pro Kopf in Deutschland liegt bei etwa
\SI{130}{GJ}\footnote{Die AGEB nennt für 2025 \SI{127.3}{GJ} (beobachtet) bzw.
\SI{132.7}{GJ} (temperaturbereinigt); hier wird gerundet mit \SI{130}{GJ}
gerechnet.} pro Jahr, was einer mittleren Leistung von rund \SI{4.1}{kW}
entspricht \cite{ageb}. Bei einem angenommenen Energiebedarf von \SI{42}{kJ} pro
KI-Anfrage\footnote{Die Annahmen von \SI{42}{kJ} pro Anfrage und \SI{7}{kW} pro
Beispielknoten stammen aus einer Beispielrechnung bei der GWDG; sie sind keine
Literaturwerte.} entsprechen \SI{130}{GJ} etwa 3,1 Millionen Anfragen pro Jahr
-- oder einem Always-on-Agenten, der für eine Person alle zehn Sekunden eine
Anfrage ausführt. Ein Beispielknoten mit vier GPUs benötigt nach dieser
Beispielrechnung etwa \SI{7}{kW}; für das Training eines großen Modells nennt
das Soofi-Paper 253.000 GPUh \cite{soofi}; daraus ergeben sich bei
ca.\ \SI{1.75}{kW} pro GPU überschlägig \SI{1600}{GJ}. Das ist eine eigene
Rechnung, keine Angabe der Quelle.

Aus dieser Rechnung folgt nicht, dass KI insgesamt nachhaltiger ist als
menschliche Arbeit. Sie vergleicht den gesamten Jahresprimärenergieverbrauch
einer Person -- inklusive Wohnen, Ernährung und Verkehr -- mit der
Betriebsenergie einer einzelnen Anfrage. Das ist kein Vergleich mit gleicher
funktionaler Einheit. Für einen belastbaren Vergleich müsste man dieselbe
Aufgabe mit denselben Systemgrenzen betrachten: bei der KI inklusive Hardware,
Kühlung, Netzverlusten und Entsorgung, beim Menschen inklusive des
Energieaufwands für dieselbe Tätigkeit. KI kann bei einzelnen kognitiven Aufgaben energetisch
günstiger sein; ob sie es im Gesamtsystem ist, hängt von Modell, Hardware,
Strommix, Auslastung und Rebound ab.

\subsection{Effizienz und Rebound}

Die IEA zeigt beide Seiten: Einerseits sinkt der Energieverbrauch pro KI-Aufgabe
rapide; andererseits steigt die Stromnachfrage von Rechenzentren im Jahr 2025 um
17\,\% und könnte sich bis 2030 verdoppeln, bei KI-fokussierten Rechenzentren
sogar verdreifachen \cite{iea}. Effizienzgewinne können also durch mehr Nutzer,
mehr Agenten und neue Anwendungen überkompensiert werden -- ein Rebound-Effekt.
Gleichzeitig kann KI selbst zur Nachhaltigkeit beitragen: Die IEA nennt
Einsparungen von 3 bis 10 Prozent bei Energiekosten in energieintensiven
Industrien \cite{iea}. Entscheidend ist, ob KI energieintensive Prozesse
substituiert oder zusätzliche Nachfrage erzeugt.

\subsection{Nachhaltigkeitskriterien}

Für die Universität folgt daraus ein Gestaltungsauftrag. KI-Nutzung muss:
\begin{itemize}[leftmargin=1.5em,itemsep=0.15em]
  \item \textbf{effizient} sein: pro Aufgabe, über die Lebensdauer der Hardware
        und über den gesamten Workflow;
  \item \textbf{bedarfsgerecht} sein: nicht jede Aufgabe braucht das größte
        Modell;
  \item \textbf{transparent} sein: Energie, Wasser und Emissionen müssen
        messbar und berichtet werden;
  \item \textbf{regenerativ} sein: Beschaffung und Betrieb müssen an
        erneuerbaren Energien ausgerichtet werden;
  \item \textbf{sozial verantwortlich} sein: Arbeitsbedingungen, Zugang und
        Machtkonzentration sind Teil der Bilanz.
\end{itemize}
Nachhaltigkeit ist damit ein Kriterium für die Gestaltung von KI in Forschung
und Lehre, kein nachgelagertes Effizienzthema.

\begin{kernpunkte}
\small
\begin{itemize}[leftmargin=1.2em,itemsep=0.15em,topsep=0.2em]
  \item \textbf{Breite:} Nachhaltigkeit umfasst Energie, Ressourcen und soziale
        Teilhabe, nicht nur Stromverbrauch.
  \item \textbf{Vergleich:} Der Menschenvergleich hat keine gleiche funktionale
        Einheit; KI kann bei Einzelaufgaben günstiger sein, im Gesamtsystem
        nicht.
  \item \textbf{Rebound:} Effizienz pro Aufgabe sinkt, die Stromnachfrage
        steigt.
  \item \textbf{Kriterien:} effizient, bedarfsgerecht, transparent, regenerativ
        und sozial verantwortlich.
\end{itemize}
\end{kernpunkte}

\section{Drei Szenarien und persönliche Prognose}

\begin{figure}[htbp]
\centering
\includegraphics[width=0.92\textwidth]{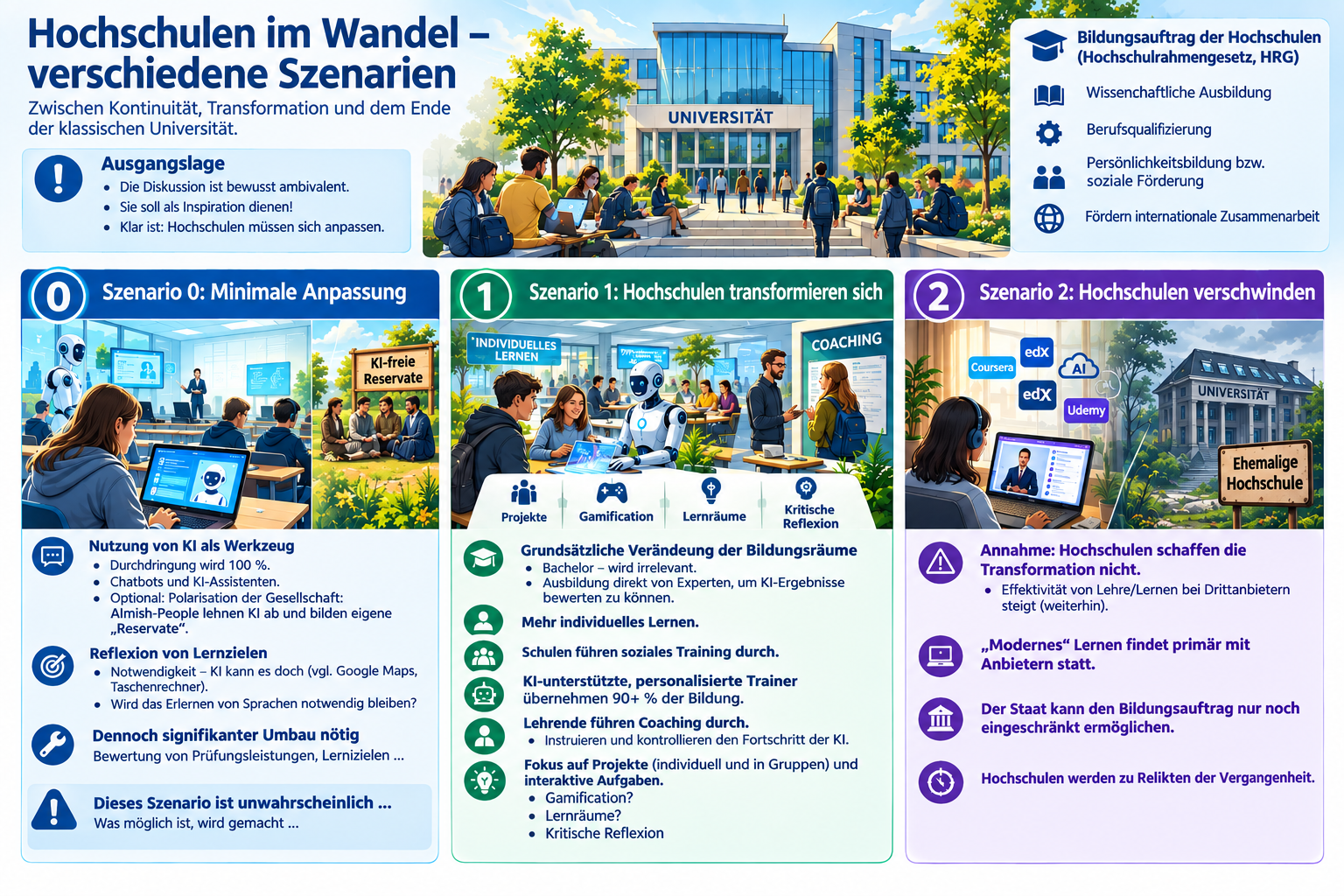}\\[0.4em]
\caption{KI-generierte Illustration der drei Szenarien. Die Textfassung im Bild
dient der Illustration; maßgeblich ist die korrigierte Fassung in diesem
Abschnitt und in Tabelle~\ref{tab:szenarien}.}
\label{fig:szenarien}
\end{figure}

Die Zukunft der Universität ist nicht determiniert. Die folgenden drei
Szenarien sind meine eigenen Denkfiguren. Sie sind keine Vorhersagen eines
exakten Zustands, sondern Denkräume. Sie helfen, Richtungen, Annahmen und die
Kosten des Nichthandelns sichtbar zu machen. Mein Prognosehorizont sind etwa
fünf bis zehn Jahre. Als Maßstab dienen die Aufgaben nach §~2 HRG: unter
anderem wissenschaftliche Ausbildung, Berufsqualifizierung, soziale Förderung
und internationale Zusammenarbeit \cite{hrg}; die Landeshochschulgesetze
konkretisieren dies. Abbildung~\ref{fig:szenarien} zeigt die drei Szenarien im
Überblick.

\FloatBarrier

\paragraph{Szenario 0: Minimale Anpassung.}
KI wird als Werkzeug in bestehende Abläufe integriert, ohne die Grundstruktur
der Hochschule zu verändern. Learning Outcomes und Prüfungen werden angepasst,
aber nicht neu gedacht. Im Kern ist das der Status quo: kein Szenario des
Wandels, sondern die Fortschreibung des Bestehenden. Manche erwarten, dass es so
kommt, weil sich Institutionen erst bewegen, wenn der Druck groß genug ist;
andere wollen KI verbieten oder aus der Lehre heraushalten. Beides läuft auf
dasselbe hinaus. Ein Verbot verlagert die Nutzung ins Verborgene, trifft die
Ehrlichen und verschenkt die Gestaltung; es führt nicht aus diesem Szenario
heraus, sondern zementiert es. Bequem ist es trotzdem, und für Institutionen
attraktiv, die schnelle Entlastung suchen. Sein Risiko liegt im isolierten
Werkzeugtraining: Studierende lernen den Umgang mit Anwendungen, aber nicht die
Fähigkeit, Ergebnisse zu beurteilen, Grenzen zu erkennen und Verantwortung zu
übernehmen. Der Status quo ist zudem nicht stabil: Wer nichts tut, überlässt
die Anpassung den Einzelnen und den Anbietern.

\paragraph{Szenario 1: Hochschulen transformieren sich.}
Die Hochschule verändert ihre Lernkultur: individuelles Lernen, Coaching,
Projekte, Gamification, kritische Reflexion und integrierte Lernräume.
KI-Trainer übernehmen einen großen Teil der Wissensvermittlung; Lehrende werden
zu Coaches und Mentorinnen. In dieser Zuspitzung verliert der Bachelor für
einfache Aufgaben an Bedeutung, weil Experten direkter ausbilden und Lernwege
flexibler werden. Die Frage ist polemisch, aber sie trifft einen Punkt: Wer
stellt noch einen Bachelor ein, wenn KI die Standardantwort mindestens so gut
liefert? Die Antwort ist nicht, dass weniger Absolventinnen und Absolventen
gebraucht werden, sondern dass sich ihre Aufgaben verschieben: weniger
ausführen, mehr zuschneiden, prüfen und verantworten. Der Bachelor bleibt, aber
er weist nicht mehr die Fähigkeit nach, Standardaufgaben zu erledigen, sondern
die Fähigkeit, sie zu beurteilen und für sie einzustehen. Der Zeitaufwand 
pro Lösung kann sinken und die Produktivität steigen; die verbleibenden Aufgaben verlangen mehr Expertise, und
die Arbeitsteilung verschiebt sich, statt zu verschwinden.
Dieses Szenario entspricht in der Stoßrichtung den Empfehlungen des Papiers,
geht aber über sie hinaus; es stellt hohe Anforderungen an Ressourcen,
Governance und die Fähigkeit der Institution, Qualität zu sichern.

\paragraph{Szenario 2: Hochschulen verschwinden.}
Die Hochschule schafft die Transformation nicht. Drittanbieter werden
effektiver, moderne Lernangebote finden primär bei ihnen statt, und der Staat
kann seinen Bildungsauftrag nur noch eingeschränkt erfüllen. Hochschulen werden
zu Relikten der Vergangenheit. Dieses Szenario ist die Risikofolie: Es zeigt,
was auf dem Spiel steht, wenn die Universität ihre Gestaltungsrolle nicht
wahrnimmt -- Qualität, Zugang und öffentliche Verantwortung.

Tabelle~\ref{tab:szenarien} fasst die Szenarien zusammen.

\begin{table}[htbp]
\centering
\small
\begin{tabularx}{\textwidth}{>{\raggedright\arraybackslash}p{2.7cm}>{\raggedright\arraybackslash}X>{\raggedright\arraybackslash}X>{\raggedright\arraybackslash}X}
\toprule
\textbf{Szenario} & \textbf{Grundlogik} & \textbf{Risiko} & \textbf{Konsequenz für die Lehre}\\
\midrule
Minimale Anpassung & Status quo: KI als Werkzeug, bestehende Strukturen & Werkzeugtraining, Relevanzverlust & nachjustierte Learning Outcomes und Prüfungen\\
Transformation & Individuelles Lernen, Coaching, projektorientierte Formate & Ressourcen-, Governance- und Überforderungsrisiken & Urteilskraft, Reflexion, integrierte Lernumgebungen\\
Verschwinden & Übernahme des Lernens durch Drittanbieter & Qualitäts-, Zugangs- und Legitimitätsverlust & Auslagerung der Lehre, Verlust der Gestaltungsrolle\\
\bottomrule
\end{tabularx}
\caption{Drei Szenarien für die Universität}
\label{tab:szenarien}
\end{table}
\FloatBarrier

Quer zu den drei Szenarien liegt ein Risiko, das ich nicht als eigenes Szenario
führe: die Anbieterabhängigkeit. Transformation kann gelingen und dennoch dazu
führen, dass Hochschulen Lerninfrastruktur, Daten und Prüfungsdaten an wenige
kommerzielle Anbieter binden. Dann steigen Tempo und Qualität, aber
Souveränität und Gestaltungsspielraum sinken. Dieses Risiko betrifft Szenario 1
ebenso wie Szenario 0; es ist eine Bedingung der Transformation, kein vierter
Zustand.

\subsection{Erfahrung, Einschätzung, Prognose}\label{sec:prognose}

\noindent\textit{Dieser Abschnitt enthält meine Erfahrung, meine Einschätzung
und meine Prognose. Historische und empirische Angaben sind zitiert; die
Prognosen sind konditional formuliert und an Annahmen gebunden.}

Ich trenne im Folgenden Erfahrung, Einschätzung und Prognose. Niemand weiß
genau, wie sich KI, Hochschulen und Arbeitsmärkte in den nächsten Jahren
entwickeln. In meiner Arbeit bei KISSKI/GWDG mit Forschenden, Studierenden und
KI-Infrastrukturen sehe ich gleichzeitig die große Produktivität, die
Unsicherheit über Rollen und die Suche nach Orientierung. Meine Erfahrung ist,
dass KI dort produktiv wird, wo klare Fragen, gute Daten und die Überarbeitung
der Prozesse selbst im Vordergrund stehen -- und dass sie dort scheitert, wo
Prozesse unklar bleiben oder KI nur in bestehende Prozesse integriert werden
soll.

Der Brookings-Artikel von Michael J. Ahn erinnert daran, dass die Universität
lange eine Institution der Wenigen war: die mittelalterliche Universität als
Gilde von Lehrenden und Lernenden, die \emph{disputatio} als zentrale Übung,
kleine Gemeinschaften und die Ausbildung von Geistlichen und Juristen. Die
industrielle Massenuniversität mit standardisierten Curricula und Vorlesungen
ist dagegen eine vergleichsweise junge Erfindung. Ich erwarte, dass KI die
Monopolstellung dieser Massenuniversität bei der Wissensvermittlung weiter
untergräbt, weil Inhalte und Erklärungen jederzeit verfügbar sind; zugleich
macht sie die ältere formative Logik wieder sichtbar \cite{brookings}.

Meine zugespitzte Prognose lautet (unter den unten genannten Annahmen):
\begin{enumerate}[leftmargin=1.5em,itemsep=0.15em]
  \item Ich halte Szenario 1 für den plausibelsten Pfad -- nicht für den
        sicheren. Das ist eine Erwartung über die Richtung, keine Vorhersage
        eines exakten Zustands.
  \item Die Massenuniversität verliert an Selbstverständlichkeit. Ich erwarte
        einen Rückgang der Nachfrage nach dem klassischen Studium als bloßem
        Berufseinstieg, nicht notwendigerweise einen Rückgang der
        Studierendenzahl insgesamt. Studium wird stärker als Bildung,
        Forschung und Leidenschaft nachgefragt. Das erhöht den Druck auf
        gebührenfreie und sozial zugängliche Angebote.
  \item Für viele wird der spätere Beruf weniger direkt an das Studienfach
        gekoppelt sein.
  \item Routinehafte Programmiertätigkeiten geraten stärker unter Druck als
        Entwicklerrollen, die Systeme entwerfen, prüfen und verantworten. Die
        Begründung ist nicht, dass Programmierung verschwindet, sondern dass
        ihre Ausführung schneller wird und sich die Knappheit zu Verständnis,
        Architektur und Verantwortung verschiebt.
  \item Ich erwarte, dass Masterstudierende selbstverständlich mit
        KI-Werkzeugen arbeiten und Ergebnisse anhand von Fachintuition und
        Urteilskraft prüfen.
  \item Promovierende und Postdocs werden stärker zu Gutachtern,
        Qualitätssicherern und Experten für Hochrisikoentscheidungen.
  \item Die Universität kehrt in Teilen zu kleinen Gruppen zurück: Seminare,
        Projekte und Disputationen gewinnen an Gewicht; die klassische
        Vorlesung verliert ihre Leitfunktion, verschwindet aber nicht überall.
\end{enumerate}

Die Prognose steht unter drei Annahmen: (1) Die Fähigkeiten von KI verbessern
sich graduell, ohne die wissenschaftliche Urteilskraft vollständig zu ersetzen.
(2) Hochschulen behalten politische Gestaltungsspielräume und finanzieren
Betreuung. (3) Arbeitgeber bewerten Kompetenznachweise weiterhin, aber nicht
ausschließlich nach formalen Abschlüssen. Beobachtbare Indikatoren wären der
Anteil studiengangsbezogener KI-Kompetenzen, das Verhältnis von Produkt- und
Prozessprüfungen, die Betreuungsrelation, die Nachfrage nach Kurzformaten und
der Grad der Anbieterabhängigkeit. Zeigen diese Indikatoren in eine andere
Richtung, ist die Prognose zu revidieren.

Die skizzierte Universität ist auf kleine Gruppen und intensive Betreuung
angelegt und damit strukturell teuer. Ob sie sozial exklusiv wirkt, hängt von
Auswahl- und Förderpolitik ab und müsste empirisch geprüft werden. Ohne
gebührenfreie Zugänge, ausreichend Betreuung, gezielte Förderung und
barrierefreie Formate droht soziale Schließung. Nach §~2 Abs.~4 HRG wirken
Hochschulen an der sozialen Förderung mit und müssen Studierende mit
Behinderungen vor Benachteiligung schützen \cite{hrg}; eine
Kleingruppen-Universität muss diesen Förder- und Teilhabeauftrag aktiv sichern.
Der Wissenschaftsrat betont die Hochschule als
sozialen Lernort: Bildung entstehe wesentlich durch Interaktion, Dissens und
Gemeinschaft; KI dürfe diesen Raum nicht verdrängen
\cite[S.~55]{wissenschaftsrat}.

Ich erwarte zugleich, dass der Druck durch kommerzielle Anbieter deutlich
zunimmt. Duolingo ist nur das sichtbarste Beispiel für einen breiteren Markt an
KI-gestützten Tutoren, die nicht mehr nur Fremdsprachen adressieren, sondern ein
breiteres Fächerspektrum \cite{duolingo}. In den USA setzen einige Hochschulen
-- etwa die Western Governors University und die Southern New Hampshire
University -- bereits auf kompetenzbasierte Modelle; Anbieter wie Google Career
Certificates bieten kurze, joborientierte Zertifikate außerhalb des
Hochschulsystems \cite{brookings}. International entstehen Anbieter mit
KI-gestützten Kursen, die über eigene Abschlussrechte verfügen \cite{the}. Werden
Universitäten also zu
Zertifizierungsstellen \cite{fortunecred}? Ich halte das für eine realistische
Gefahr -- nicht für eine ausgemachte Sache. Die Hochschule verliert dann, wenn
sie ihr Alleinstellungsmerkmal nicht in Formation, Urteil und Verantwortung
definiert.

Die Nachfrage nach modernen Lernformaten wie Duolingo ist kein Zufall: Diese
Formate versprechen schnelles, kleinteiliges und unmittelbar anwendbares Lernen.
Warum sollte jemand fünf Jahre studieren, wenn er in zwei Jahren auf dem
Arbeitsmarkt sein kann -- zumal in einer Arbeitswelt, die sich schnell verändert? Ich
erwarte, dass modularisierte, kürzere Bildungswege und portable
Kompetenznachweise stark an Bedeutung gewinnen. Die Universität wird darauf
antworten müssen, ohne sich auf App-Logik zu reduzieren.

Ich spitze hier bewusst zu. Niemand weiß, ob es so kommt. Aber ich halte die
Richtung für wahrscheinlicher als den Stillstand: Die Universität, die nur
Inhalte verwaltet, verliert ihre Daseinsberechtigung. Die Universität, die
Urteil, Beziehung und Verantwortung formt, gewinnt sie zurück. Szenario 0 halte
ich für eine Übergangserscheinung; Szenario 2 bleibt das Risiko, wenn die
Transformation verschlafen wird. Ich erwarte außerdem, dass physische Arbeit auf
absehbare Zeit erhalten bleibt, weil Automatisierung nicht nur eine technische,
sondern auch eine wirtschaftliche Frage ist. Die gegenwärtige Transformation
erscheint mir ungewöhnlich schnell. Menschen sind anpassungsfähig -- aber
Anpassung allein genügt nicht.

\begin{kernpunkte}
\small
\begin{itemize}[leftmargin=1.2em,itemsep=0.15em,topsep=0.2em]
  \item \textbf{Szenarien:} minimale Anpassung als Status quo, Transformation,
        Verschwinden; Szenario 1 ist der plausibelste Pfad, Szenario 2 die
        Risikofolie.
  \item \textbf{Querschnitt:} Anbieterabhängigkeit bedroht Souveränität und
        Gestaltungsspielraum.
  \item \textbf{Prognose:} Studium wird stärker Bildung; Routineprogrammierung
        gerät unter Druck; Promovierende und Postdocs werden zu Gutachtern;
        kleine Gruppen gewinnen.
  \item \textbf{Vorbehalt:} Annahmen und Indikatoren sind benannt; soziale
        Schließung muss aktiv verhindert werden.
\end{itemize}
\end{kernpunkte}

\section{Grenzen der Argumentation}

Die vorliegende Argumentation hat Grenzen:
\begin{itemize}[leftmargin=1.5em,itemsep=0.15em]
  \item Die Szenarien und die persönliche Prognose sind Denkfiguren, keine
        empirisch validierten Vorhersagen.
  \item Die empirische Basis ist selektiv; sie stützt sich auf wenige Studien
        und ersetzt keine systematische Literaturübersicht.
  \item Urteilskraft und Lernerfolg lassen sich nur indirekt messen; die
        Empfehlungen sind normativ, und ihre Wirkung ist in diesem Papier nicht
        evaluiert.
  \item Die Nachhaltigkeitsrechnung ist eine Größenordnung, keine Ökobilanz:
        Herstellung, Wasser, Entsorgung und Rebound sind nicht vollständig
        erfasst.
  \item Die Perspektive ist auf öffentliche Hochschulen in Deutschland
        fokussiert, mit Schwerpunkt auf Forschungsuniversitäten; andere
        Hochschultypen und Länder können abweichen.
\end{itemize}
Die Empfehlungen sind normativ, nicht empirisch getestet.

\section{Fazit und Empfehlungen}

Das folgende Fazit beschreibt, was aus meiner Sicht die Universität tun sollte.
Die Universität steht nicht vor der Frage, ob sie KI
nutzen soll -- ein Werkzeug, das so praxisrelevant ist, muss auch gelehrt
werden. Sie steht vor der Frage, welche Art von Bildung sie in einer Welt
ermöglichen will, in der KI allgegenwärtig ist. Die Antwort darf nicht in der
Addition einzelner Werkzeugkurse bestehen. Sie muss in einer curricularen und
institutionellen Verschiebung liegen: von der Werkzeugkompetenz zur Urteilskraft,
von der isolierten Produktprüfung zur Verbindung von Produkt und Prozess, von der
individuellen Praxis zur verantwortlichen Governance. Die Szenarien machen die
Alternative sichtbar; Anbieterabhängigkeit kommt als Querschnittsrisiko hinzu.

Dafür lassen sich sechs Empfehlungen formulieren. Sie sind nach
Umsetzungshorizont geordnet, nicht nach Wichtigkeit: Die ersten beiden sind
kurzfristig und ohne neue Infrastruktur umsetzbar; die folgenden vier brauchen
Personal, Zeit oder eigene Infrastruktur. Die erste setzt den Rahmen: ein
Code of Conduct, der für alle gilt. Barrierefreiheit und Nachhaltigkeit sind
Querschnittskriterien; sie gehören in jede der sechs Empfehlungen.

\begin{enumerate}[leftmargin=1.5em,itemsep=0.2em]
  \item \textbf{Einen Code of Conduct beschließen und klare Regeln
        durchsetzen.}
        Der Code soll KI nicht verbieten, sondern eine gemeinsame Haltung
        sichtbar machen: Studierende sollen verstehen, warum und wie sie lernen;
        Lehrende, wie sie lehren und Studierende unterstützen. Er benennt die
        Erwartungen, die Universität und Lehrende an Studierende haben, und das
        Selbstverständnis, aus dem diese Erwartungen kommen -- und was
        Studierende umgekehrt erwarten dürfen. Transparenz ist dabei der zentrale
        Wert: Erwartungen werden klar benannt, Regeln offen kommuniziert und
        Entscheidungen nachvollziehbar gehalten.

        Damit das trägt, braucht es zwei Instrumente: eine Ordnung mit
        Rechtsfolgen, die Offenlegung, Zitierweise, Daten und Verfahren regelt,
        und einen unverbindlichen Code als Haltungsdokument. Die Ordnung
        beschließt der Senat auf Grundlage des Landesrechts; der
        Prüfungsausschuss entscheidet, die Ombudsstelle berät. Welche Werkzeuge
        in welcher Lehrveranstaltung und in welcher Übung zugelassen sind,
        regelt die Prüfungsordnung am Gegenstand des Fachs -- so wie
        ein Taschenrechner in der ersten Klasse noch nicht erlaubt ist. Der
        Rahmen gilt hochschulweit; die fachliche Ausgestaltung bleibt bei den
        Studiengängen.
  \item \textbf{KI ermöglichen: Recht und Zugang klären.}\par\noindent
        KI-Nutzung, Nachteilsausgleich, Standardalternativen und Rechtsschutz
        gehören in die Prüfungsordnung. Zugang ist eine Teilhabefrage: Alle
        Studierenden brauchen einen Zugang über die Hochschule, nicht über ein
        privates Abo. Er lässt sich über eine Campuslizenz oder ein
        Verbundangebot\footnote{Etwa über die nationalen KI-Servicezentren.}
        bereitstellen; freie und offene Anbieter
        sind zu bevorzugen. Eine Hochschule, die auf Kleingruppen und intensive
        Betreuung setzt,
        darf die soziale Förderung und den Benachteiligungsschutz nach §~2
        Abs.~4 HRG nicht verdrängen \cite{hrg}. Nach meiner Einschätzung
        kostet das vor allem
        Abstimmung und Personal, nicht primär neue Infrastruktur.
  \item \textbf{Das Curriculum auf ein gemeinsames Fundament stellen.}
        KI-Kompetenz braucht ein gemeinsames Fundament und systematische fachliche
        Einbettung in alle Lehrveranstaltungen, kein separates Werkzeugmodul.
        Das Fundament umfasst Datenkompetenz, Modellkritik, Datenschutz,
        Urheberrecht und die Folgen der Nutzung; die fachliche Einbettung
        bearbeitet dieselben Fragen am Gegenstand des Fachs. KI gehört nicht in
        ein Verbot, sondern in eine systematische Lehre: Werkzeuge werden dort
        zugelassen, wo sie das Lernen unterstützen, und als kritischer
        Reflexionspartner genutzt; zuerst wird das Verständnis aufgebaut. Das
        ist in bestehenden Modulen möglich, kostet aber Curriculumsarbeit und benötigt
        Qualifizierung.
  \item \textbf{Prüfungsformate auf die Verbindung von Produkt und Prozess
        umstellen.}
        Mehrere Evidenzwege, Reproduktionsaudits, Verteidigung und Portfolios
        sind personalintensiv und müssen barrierefrei gestaltet sein. Piloten
        brauchen vorab definierte Kriterien, mindestens zwei unabhängige
        Beurteilende und eine Auswertung, die Beurteilerübereinstimmung,
        Bestehensquoten und eine Transferaufgabe berichtet, nicht Zufriedenheit.
        Bleibt die Differenz nach zwei Semestern unter dem vorab gesetzten Wert,
        ist die Empfehlung zu revidieren. Bei fixem Budget geht
        mehr Prüfungsaufwand zulasten der Aufnahmekapazität; das gehört in die
        Kapazitäts- und Curriculumsrechnung. Die Integration formativer
        Bewertungsformate, etwa in von Tutorinnen und Tutoren angeleiteten
        Kleingruppen, könnte helfen, Aufwand und Lernerfolg in Einklang zu
        bringen.
  \item \textbf{Lehrende entlasten und qualifizieren.}
        Coaching, Prozessbegleitung und Portfolio-Bewertung brauchen Zeit,
        Qualifikation und eine Anrechnung auf das Lehrdeputat. Zwei Engpässe
        sind zu lösen: Es fehlt die Zeit, und es fehlen skalierbare Angebote und
        Partizipationsformate für alle Dozierenden. Beides löst nicht die
        einzelne Lehrperson, sondern der Verbund: Zentrale Angebote werden
        gemeinsam aufgebaut, statt an jedem Lehrstuhl neu; Austauschforen und
        Communities of Practice sorgen für Peer-Feedback und geteilte
        Materialien. Konkret heißt das: ein Richtwert für die Anrechnung (zum
        Beispiel eine SWS je 20 begleitete Portfolio-Studierende), Freistellung
        im ersten Durchlauf eines neuen Formats, Zeit für die Teilnahme an
        Austauschformaten und Weiterbildung als Voraussetzung für den Einsatz
        neuer Formate -- nicht als Pflicht für alle. Berufungen und Lehrpreise
        sollten diese Arbeit sichtbar machen; sonst bleibt die Innovation
        individuelles Engagement.
  \item \textbf{Offene, souveräne Infrastruktur unterstützen.}
        Offene Schnittstellen, offene Standards und Exit-Klauseln sind
        Bedingungen jeder Beschaffung, nicht späteres Wunschdenken.
        Daten dürfen nicht bei Drittanbietern außerhalb der EU liegen; ein
        Anbieterwechsel muss ohne Datenverlust möglich sein. Wo gleiche
        Leistung erreichbar ist, gilt Open Source; Betrieb und Weiterentwicklung
        sollen in Verbundinfrastruktur liegen.
\end{enumerate}

Die sechs Empfehlungen sind keine Projektliste, sondern ein Strukturprogramm.
Die Universität sollte nicht davor zurückschrecken, alles im Kontext zu
hinterfragen und neu zu denken: Lernziele, Ausbildung und Bildung, das Ergebnis
des Studiums und das Selbstverständnis der Universität -- welche Werte sie
verkörpert und welche Haltung sie bildet. Standards müssen für ganze
Studiengänge und möglichst hochschulweit gelten: wie KI in Prüfungen
zugelassen und dokumentiert wird, wie Produkt- und Prozessanteile gewichtet
werden, wie Zugang, Barrierefreiheit und Ressourcenverbrauch gesichert werden.
Die Lehrkonzepte, die es braucht, sind seit Jahrzehnten bekannt: formative
Prüfungen, Feedbackschleifen, Portfolios. Sie wurden nicht umgesetzt, weil
die Universität auch ohne sie funktionierte. Genau das ändert sich jetzt.

Die Hochschule muss die Fähigkeit stärken, den Wandel zu deuten, zu gestalten
und zu verantworten. Ihre Aufgabe ist nicht, Studierende auf die Werkzeuge
von heute vorzubereiten, sondern sie zu befähigen, die Fragen von morgen zu
stellen und zu bearbeiten.
Kritisches Denken und gesunder Menschenverstand lassen sich nicht an KI
delegieren; sie müssen gelehrt, geübt und geprüft werden.
Das Noimozän ist damit kein Fahrplan, sondern eine Erinnerung: Die Hochschule muss
den Geist, nicht nur die Werkzeuge, organisieren.

\section*{Danksagung}

Dieses Papier wurde von mir geschrieben, ist aber stark durch Gespräche in
Göttingen und mit Kolleginnen und Kollegen aus Forschung, Lehre und
Infrastruktur geprägt. Ich danke allen, die durch Fragen, Kritik und praktische
Einblicke dazu beigetragen haben.

Bei der inhaltlichen Diskussion sowie der sprachlichen und strukturellen
Überarbeitung hat DeepSeek V4.1 unterstützt. Die inhaltliche Prüfung und Auswahl
sowie die Verantwortung für den Artikel liegen vollständig bei mir.

\begin{tcolorbox}[colback=gray!5,colframe=gray!40,title=Über den Autor,arc=1mm,boxrule=0.4pt,left=6pt,right=6pt,top=6pt,bottom=6pt]
\noindent
\begin{minipage}[t]{0.22\linewidth}
\vspace{0pt}
\includegraphics[width=\linewidth]{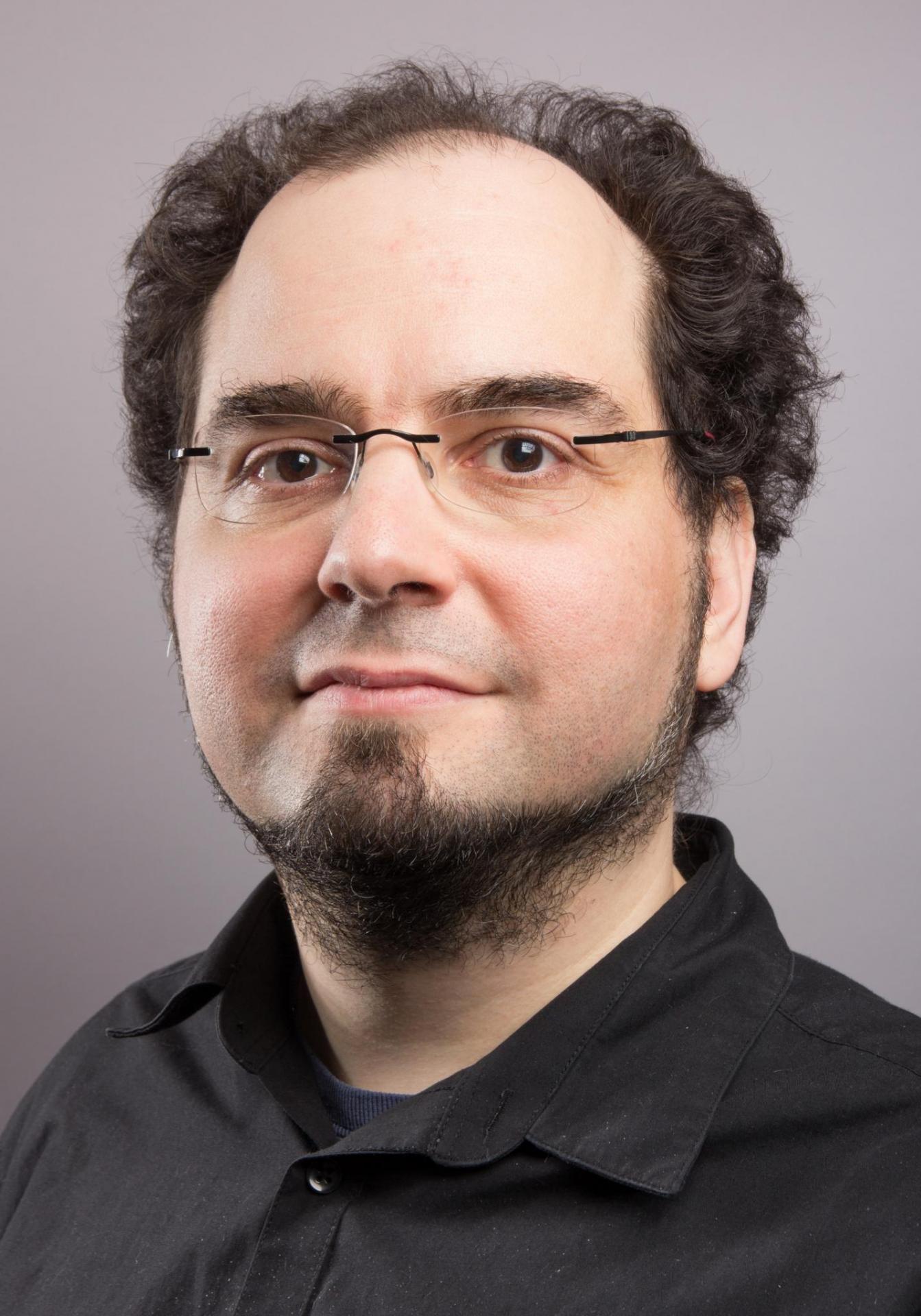}
\end{minipage}\hfill
\begin{minipage}[t]{0.74\linewidth}
\vspace{0pt}
\small\raggedright
\textbf{Prof. Dr. Julian Kunkel} ist Professor für Informatik an der Georg-August-Universität Göttingen,
Koordinator des KI-Servicezentrums KISSKI.
Von 2024--2027 ist er Studiendekan in der Lehreinheit Informatik der Universität.
Er ist ein stellvertretender Leiter der GWDG, leitet die Arbeitsgruppe
Hochleistungsrechnen und forscht zu parallelen I/O-Systemen, der Konvergenz
von Hochleistungsrechnen und Cloud, KI-Diensten,
Leistungsanalyse, der Verwaltung von Clustersystemen und wissenschaftlicher
Softwareentwicklung. Er ist Gründungsmitglied von IO500, dem Virtuellen Institut
für I/O (VI4IO) und dem HPC-Zertifizierungsforum.

In der Lehre beschäftigt er sich mit KI-Methoden in der Wissenschaft,
Hochleistungsdatenanalyse, skalierbaren Systemen und guter wissenschaftlicher
Praxis.

\medskip
\noindent
Kontakt: \href{mailto:julian.kunkel@gwdg.de}{julian.kunkel@gwdg.de}
\end{minipage}
\end{tcolorbox}

\end{document}


\maketitle

\begin{abstract}
\noindent
Artificial intelligence is transforming our society, from work environment to the expectations on academic education. 
The challenges are not
fundamentally new: every generation has encountered tools that changed familiar
activities. What is different is the speed, the reach and the quality of the
change -- and the opacity, concentration of power and global simultaneity in
which it takes place.

This produces anxieties and frustration that must be taken seriously. I am
convinced that we can shape this change -- but only if we actively do so.
Reacting is not enough: the change will not get better because we endure it. We
must help to shape it: in teaching, in examinations, in the rules and in the
infrastructure. This paper argues that the university must transform and re-invent itself but must not reduce its teaching to instruction in AI tools. At the centre of student competences must stand the ability to ask questions, critical thinking, judgement, common sense, reflection and
responsibility.

At the same time, the university must allow AI: with clear rules and a code of
conduct that does not prohibit but specifies which tools are permitted when;
with access for all students; with formative examinations; and with open,
sovereign infrastructures. The shift in competences caused by technology, the
transformation of STEM professions, the relationship between STEM and the
humanities, three institutional scenarios and the concept of integrated
research environments are brought together. From this follow six recommendations
for curricula, examination formats, the role of teachers and institutional
governance. Sustainability and accessibility are treated as cross-cutting
criteria. The exchange of information and experience, events and critical voices
are part of this shaping -- on an equal footing and with the aspiration to determine
the path ourselves.
\end{abstract}

\noindent\textbf{Keywords:} artificial intelligence, Noimocene,
competence shift, university teaching, critical thinking, judgement,
co-creation, code of conduct, technological sovereignty, Integrated Science
Environments, academic education, resource consumption.

\section{Introduction}

Artificial intelligence is not another software category that fits into
existing processes. It changes which activities can be automated, which
expertise becomes scarce and what expectations are placed on academic work. For
the university this is a double challenge: it must enable research that
increasingly works with AI, and it must prepare students for a world of work
whose roles change faster than curricula.

The public debate oscillates between utopia and dystopia
\cite{tegmark} and often concentrates on tools, productivity and examination
cheating. That falls short. The real question is what academic education means
when routine activities -- text production, programming, data analysis,
research -- can be delegated to machines on a large scale. If the university
responds to this only with tool training, it educates consumers. Tool training
here means isolated application training, not every use of a tool; even a good
tool course can be part of an education aimed at judgement. If the university
places critical thinking, questioning competence, judgement, common sense and
responsibility at the centre, it educates shapers.

In what follows, judgement means the ability to examine assumptions under
uncertainty, to weigh evidence and to arrive at a justified decision. Critical
thinking denotes the practice of carrying out this examination methodically;
questioning competence denotes the ability to formulate a problem in such a way
that it becomes workable. Common sense is the ability to check orders of magnitude,
costs and consequences for plausibility. The terms are not used synonymously in
this text: questioning competence constitutes the problem, critical thinking
examines it methodically, judgement decides situationally, common sense checks
plausibility.

The impression that AI is changing teaching may be accurate; substantively it is
not new. Every generation has encountered tools that shifted familiar
activities. What is new is how quickly, how broadly and how opaquely this
happens: models are replaced within months, their effects are hard to verify,
and control over data and computing resources lies with a few providers. I read
the current debate as an expression of anxieties and frustration: students fear
for their career prospects, teachers see their work reinterpreted, employees
lose their jobs. Such feelings are not a weakness and not a marginal phenomenon;
they are part of the situation and must be taken seriously. Anyone who ignores
them loses the people who are supposed to carry the change.

\subsection{The Noimocene as a Figure of Thought}

The figure of thought of the \emph{Noimocene} captures this shift. It is not an
official geological epoch but a cultural age in which knowledge, networking and
AI become the formative force. The term borrows from the noosphere -- the sphere
of collective thought that goes back to Teilhard de Chardin and Vernadsky
\cite{teilhard,vernadsky}. Noimocene thus designates a perspective, not a state
that simply comes about: how does society change when knowledge and cognitive
performance become ubiquitous through AI systems?

The difference from the Anthropocene matters. The Anthropocene describes the
planetary efficacy of humans; the Noimocene asks about the efficacy of thought,
data and machines. It is not a technocentric narrative of progress. On the
contrary: the more decisions are delegated to AI, the more important
interpretation, judgement and responsibility become. The noosphere is therefore
a space in which humans must redefine their role, not a place where they
disappear.

For the university this figure of thought is central because it shifts the
university's mandate: not only to transmit knowledge but to examine, interpret
and use knowledge responsibly. Noimocene is thus not a prognostic term but a
heuristic framework that structures the questions of this paper. In operational
terms, for teaching this means: students must learn to think through the
conditions of knowledge production -- which data, models, institutions and power
relations make a result possible, and who bears the consequences.

\subsection{On the Design of this Paper}

The paper deliberately distinguishes three levels:
\begin{itemize}[leftmargin=1.5em,itemsep=0.15em]
  \item \textbf{Facts and empirical findings}: they are cited with sources.
  \item \textbf{Experience and professional assessment}: they are identified as
        such.
  \item \textbf{Scenarios and forecasts}: they are figures of thought, not
        assertions of fact.
\end{itemize}
The levels are kept separate in the text. Where I depart from established
knowledge, I mark this as an assessment, scenario or forecast -- not as fact.
This also applies to statements that sound empirical but serve only as
illustration; they are marked accordingly in the text.
Where the following refers to the higher education institution
(\emph{Hochschule}), this means the institution as a whole; where the research
university is meant, the text speaks of the university (\emph{Universität}). The
recommendations are addressed to higher education institutions as a whole; the
focus is on research-intensive universities, because research and teaching are
closely coupled there. Findings relating to universities of applied sciences
(HAW) are identified as such.

The argument unfolds in several steps. First, the state of the debate is
outlined. Then the question is asked how technology shifts competences. Next,
the change in work and in the disciplines is described. After that the question
is asked what remains despite automation. The consequences for teaching are then
developed and the higher education institution is considered as an institution.
This is followed by the \emph{Integrated Science Environments} as an example of
how the role of the computer is changing. Sustainability is then classified as a
cross-cutting consideration. The conclusion consists of three institutional
scenarios, my personal forecast, the limits of the argument and the final section
with concrete recommendations.

\begin{keypoints}
\small
\begin{itemize}[leftmargin=1.2em,itemsep=0.15em,topsep=0.2em]
  \item \textbf{Starting point:} AI changes activities, expertise and
        expectations; the university must enable research and prepare students
        for changed roles.
  \item \textbf{Guiding question:} What does academic education mean when
        routine work can be delegated to machines?
  \item \textbf{Thesis:} Isolated tool training educates consumers; critical
        thinking, questioning competence and judgement educate shapers.
  \item \textbf{Concepts:} judgement, critical thinking and questioning
        competence are defined separately and not used synonymously.
  \item \textbf{Framework:} the Noimocene as a heuristic figure of thought;
        facts, assessments and scenarios remain separate.
\end{itemize}
\end{keypoints}

\section{How Others Interpret the Change}

The debate about AI and society is not a single block. Four positions can be
distinguished, each setting different accents.

\paragraph{Techno-optimism.}
Brynjolfsson and McAfee interpret AI as a general-purpose technology that
increases productivity and complements human work \cite{brynjolfsson}. Their
perspective makes the opportunities visible. But it underestimates how unequally
productivity gains are distributed and how strongly institutional rules
determine whether AI complements or replaces human work.

\paragraph{Political economy.}
Acemoglu and Johnson stress that technological development is not a matter of
fate but is shaped by power, institutions and countervailing power
\cite{acemoglu}. The WEF Future of Jobs Report 2025 expects that by 2030 around
39\,\% of employees' core competences will change, and names skill gaps as the
greatest obstacle for companies \cite{wef}; what is decisive, however, is who
determines the direction of technology. This perspective explains inequality but
does not yet offer concrete didactics.

\paragraph{Critical AI research.}
Crawford describes AI as an extractive infrastructure: it needs data, labour,
raw materials and energy, and it is not neutral \cite{crawford}. This view
sharpens awareness of power, exploitation and ecological costs. However, it often
stops at critique and says little about how higher education institutions can
build the competence to shape technology.

\paragraph{Safety and human control.}
Russell and Tegmark ask about alignment, control and human values
\cite{russell,tegmark}. They remind us that technical capability must not be
equated with responsibility. Their focus is on systems and risks; the social and
institutional conditions of knowledge production remain secondary.

\paragraph{Synthesis.}
For this paper this yields an intermediate position: AI has features of a
general-purpose technology, but whether it unfolds as one is itself politically
and institutionally conditioned. The German Ethics Council asks whether
delegation to AI expands or diminishes responsible action and human authorship
\cite{ethikrat}; autonomy, democracy and equality are the guiding considerations.
The university must therefore do both: use the opportunities of technology and
help shape the conditions of its responsibility.

\begin{keypoints}
\small
\begin{itemize}[leftmargin=1.2em,itemsep=0.15em,topsep=0.2em]
  \item \textbf{Four positions:} techno-optimism, political economy,
        critical AI research, safety and human control.
  \item \textbf{Balance:} each view explains one aspect; none on its own provides
        a teaching approach or governance.
  \item \textbf{Intermediate position:} AI has features of a general-purpose
        technology; its unfolding can be shaped politically and institutionally.
  \item \textbf{Criterion:} use opportunities and help shape responsibility --
        responsible action and human authorship, oriented towards autonomy,
        democracy and equality.
\end{itemize}
\end{keypoints}

\section{The Change in Work and the New Role of the Disciplines}

\subsection{Technology and the Shift in Competences}

Technology rarely replaces a single activity in isolation. It changes which
activities are still carried out at all, which competences remain scarce and
which new dependencies arise. Three patterns can be distinguished:
it \emph{replaces} routines, it \emph{extends} room for action, and it
\emph{shifts} the demands on judgement and responsibility. Anyone who keeps
these patterns apart avoids two errors: the assumption that technology simply
makes competences superfluous, and the assumption that it can replace judgement.
The following examples are illustrations, not a systematic history of
technology; they show the pattern, not the whole story.

\paragraph{Map reading and navigation.}
Reading maps used to be an everyday skill: those who did not know their way
around got lost, and anyone travelling alone had to accept detours and laborious
orientation. Navigation devices and Google Maps have changed this. Many people
today drive routes by car that they would not have covered without technical
support; even someone with little practice in map reading can drive longer
distances alone. This is a real gain in competence, not merely a loss. At the
same time, which competences are relevant shifts: step-by-step matching of map
and road is replaced by checking whether the proposed route fits reality.
Anyone who uses the technology without reflection follows blindly. Again and
again there are reports of people who followed the route blindly and ended up in
water or in a field because the data were wrong. Such examples are not anecdotes
about stupidity; they show that the technology replaces map reading but not the
judgement of whether the route is plausible.

\paragraph{Arithmetic and calculators.}
The situation with arithmetic is similar. The abacus, written calculation
methods and later the calculator took over routines without making the
understanding of basic arithmetic superfluous. 
Anyone who wants to estimate
orders of magnitude, check results for plausibility and recognise errors must
continue to understand what the machine does. The decline in pure arithmetic
skill that popular articles report is therefore not a loss in itself, as long as
the understanding of what is being calculated, and whether the result can be
right, is preserved \cite{frrechnen}. 
In the school, children still learn these competences and these competences matter. 
The spreadsheet changed calculation at work
but did not replace the understanding of balance-sheet logic, model assumptions
and plausibility. The relevant competence shifts from executing to checking and
modelling but we still learn them ground up.

\paragraph{Reading, writing and memory.}
Writing and printing, too, have shifted competences. External memory,
standardised texts and mass reproduction relieved the burden of memorisation but
did not replace reading and writing. Ghostwriting has always existed; what is new
is that a machine produces the text in seconds. Anyone who merely consumes texts
without understanding them loses the ability to check sources, reconstruct
arguments and take responsibility for their own writing. Word processing and AI
text generation repeat this pattern: they take over routines of formulation, but
not the checking of sources, the justification of statements and authorship.

\paragraph{Further examples.}
Search engines have made finding information easier but have not replaced
evaluating sources. Translation tools have lowered language barriers but have not
made intercultural judgement superfluous. CAD has changed technical drawing but
has not replaced the understanding of design, tolerances and materials.
Statistical software has accelerated analysis but has not taken over model
selection and the interpretation of results. In all cases the same holds: the
technology extends room for action and at the same time shifts which competence
becomes scarce.

\paragraph{Medicine and triage.}
Tasks are shifting in medicine as well. AI systems can support the assessment of
clearly circumscribed findings -- for example in the analysis of images and ECG
data or in the assessment of skin changes -- and can pre-filter routine findings
more quickly. In the United Kingdom, deciding whether a doctor's appointment is
needed and which care pathway patients belong to is often part of the role of
nurses in primary care and telephone triage. This relieves doctors and can
shorten waiting times; whether it is more productive overall depends on quality,
documentation and liability. At the same time the competence profile changes:
doctors increasingly become assessors and the people responsible for unclear cases;
nurses need extended diagnostic and communication skills; AI systems must be able
to indicate when they are uncertain. The simple diagnosis becomes delegable, but
responsibility for the boundary between a simple and a difficult decision does
not.

Table~\ref{tab:kompetenzverschiebung} summarises the patterns.

\begin{table}[htbp]
\centering
\footnotesize
\begin{tabularx}{\textwidth}{>{\raggedright\arraybackslash}p{3.0cm}>{\raggedright\arraybackslash}p{3.2cm}>{\raggedright\arraybackslash}X>{\raggedright\arraybackslash}p{3.3cm}}
\toprule
\textbf{Technology} & \textbf{Routine replaced} & \textbf{Newly relevant competence} & \textbf{New risk}\\
\midrule
Navigation & map reading & checking the route, plausibility & blind following\\
Calculator & mental arithmetic & estimating, checking, modelling & false precision\\
Text/AI tools & formulating, spelling & structuring, checking sources, authorship & superficiality, attribution\\
Search engine & finding information & evaluating, triangulating & filter bubbles, misinformation\\
Translation & foreign-language routine & intercultural judgement & misunderstandings\\
CAD & technical drawing & design, tolerances, materials & design errors\\
Statistical software & calculation & model choice, interpretation & spurious correlation\\
AI diagnostics & standard findings & checking findings, recognising limits & false certainty, liability\\
Nursing triage & doctor's appointment as first step & prioritising, communicating & misjudgement, unequal access\\
\bottomrule
\end{tabularx}
\caption{Examples of technology, shifted competences and new risks}
\label{tab:kompetenzverschiebung}
\end{table}
\FloatBarrier

The examples do not tell a linear story of loss. They show a redistribution of
competences: what disappears in one place becomes more important in another --
and the new competences are not automatically present.

For the university this does not imply defending old routines for their own
sake. Map reading, mental arithmetic and the ability to understand a text are
not important because they used to be important, but because they form the basis
for checking technical output, recognising limits and taking responsibility. The
university should therefore not preserve tools and routines, but strengthen the
competences that still carry when the tool changes: formulating questions,
developing approaches to solutions, checking results, weighing sources,
understanding models and assessing consequences.

\subsection{What the Data Show}

With this pattern in the background, the current change can be described more
precisely. The change appears fast and confusing. A survey of 817
STEM employees in Germany in summer 2026 (YouGov on behalf of the recruitment
consultancy SThree) shows: 38.4\,\% of respondents reported AI-related team
departures in the past twelve months. As the main reason for the departures,
52.2\,\% of those affected stated that their work had changed
\enquote{beyond recognition}; 46.5\,\% complained of a lack of development
prospects; for 36.9\,\% the workload was no longer bearable
\cite{faz}. At the same time, 66.8\,\% of AI users report higher team
productivity. I read the survey as an indication of an upheaval, not as a
marginal finding: work, roles and qualification requirements are changing at the
same time. The findings argue for reviewing previous practice. The survey
provides a differentiated insight into the experiences of 817 employees; it is not
representative of all STEM employees. The WEF report cited above is a global
employer survey and not evidence of a decline in programming employment in
Germany.

Germany enters this shift with a digitalisation backlog. In a representative
Bitkom survey of 603 companies with 20 or more employees, in March 2025 only
32\,\% described themselves as digitalisation leaders and 64\,\% as laggards;
53\,\% placed Germany in the middle of the field, 22\,\% among the laggards and
5\,\% far behind. 73\,\% said that the German economy had lost market share
because digitalisation was too slow \cite{bitkom2025}. This backlog is a risk and
an opportunity at the same time. AI can lower the entry threshold for digital
tools: tasks for which budget, staff or courage were previously lacking can be
handled with little effort. Whether this leads to catching up depends on the
quality of data, processes and responsibility -- not on the model. My assessment
is that AI does not automatically close the gap; it makes the gap visible and
shifts attention to where data and responsibilities are missing.

For the university, what matters here is that the change does not only affect
professions but the structure of disciplinary work. In STEM subjects, pure
execution loses value: the routine writing of code, the standard procedure of
data analysis, the repetition of familiar analysis steps. Value creation shifts
towards formulating questions, selecting data and models, evaluating results and
taking responsibility. This brings work in STEM subjects closer to practices that
have long been central in the humanities: interpretation, contextualisation,
source criticism and judgement.

What is needed is therefore a profile that takes up a problem, designs a
concrete solution, builds it with the available tools and stands behind its
operation. Whether the title \enquote{solution engineer} will become established
for this is open; the term is an analytical ascription, not an established job
title. It makes visible that the shift towards the question does not make the
solution superfluous. Anyone who only asks and evaluates but builds nothing
remains dependent on those who build.

This is not a devaluation of STEM subjects. Disciplinary knowledge remains the
prerequisite for judgement; without knowledge of the subject, an AI result cannot
be meaningfully checked. But the linear coupling of study, professional career
and secure occupational profile is loosening. Studying thus becomes more strongly
what the humanities have always claimed for themselves: education, not merely
training for the first job. The formula \enquote{STEM \emph{with} humanities
depth} therefore means an extension of the disciplines' capacity for reflection,
not a levelling.

The justification is one of educational theory, not of labour market policy: it is about
judgement and responsibility, not about employability. That the labour market
benefits from this is a possible side effect -- and a separate empirical question
that this paper does not answer.

\subsection{From Programming to Responsibility}

The survey points to changed requirements; the restructuring reported above is
first of all evidence of cost pressure. Routine tasks are displaced. I expect that market value
will migrate from execution to understanding, to design and to responsibility.
Robust labour market data on the extent of displacement are missing in this
paper. This does not mean that programming becomes entirely worthless. At the
same time, my hiring behaviour in research and development projects is changing.

In May 2026 Meta cut around 8,000 jobs in the course of an AI restructuring
\cite{meta}. In July 2026 Microsoft announced the elimination of 4,800 jobs
\cite{microsoft4800}; the measure is linked to an Xbox restructuring. In October
2026 this was followed by the offer of severance packages to around 60,000
employees
\cite{reuters60k}. In November 2026 Google extended voluntary severance packages
to several countries \cite{google}. This affects not only developers but broad
workforces. The examples are not causal proof of an AI effect but an indication
of the cost and efficiency pressure under which AI investments take place.

My experience from working with AI infrastructures is that experts remain
indispensable, especially in projects with high cost or ethical risks. Nobody
wants an AI-generated aircraft to be developed and put into production
automatically. Human-in-the-loop is a quality and oversight requirement, not a
nostalgic addition: a human must check results, question assumptions, assess
risks and take responsibility. The EU AI Act explicitly requires human oversight
for high-risk systems (Art.~14) \cite{euaiact}. The university educates
specialists for this role. In my assessment, this requires doctoral graduates and
specialists who carry research, teaching and quality assurance.
But how are those experts trained when there are no longer positions as junior
programmers?

The role of the solution engineer can be grasped more precisely from the
technical side. In my experience, AI-native computing -- the practice of
developing solutions primarily with AI tools -- can significantly reduce the cost
and time required for concrete applications. Prototypes, interfaces and analyses
can be created faster; what used to be a project can become a task. This can
increase throughput, and the bottleneck shifts from writing to deciding: which
solution is the right one, which data may be used, which tests are missing, who
is liable in the event of an error? To laypeople an AI solution looks credible
even when security aspects are missing; only someone who knows the field can
judge it. The solution becomes cheaper, the assessment does not. A compiler that
someone co-designs with AI still needs someone who takes responsibility for
architecture and security.
For production systems a functioning prototype is not enough. Tests, monitoring,
error handling, updates and an accountable body that carries the responsibility are still
needed.

Industry knows this separation. In many sectors it has long been customary to
outsource the implementation of interfaces and entire system components without
giving up responsibility for architecture, data protection, security and
operation. Outsourcing was a division of labour, not an evasion of
responsibility. The same applies to AI: whoever creates a solution with a model
remains responsible for the production system. The university should therefore
teach not only programming but solution engineering: cutting problems to size,
building solutions, testing limits and taking responsibility for operation.
Programming is part of this; the difference from classical software development
lies in responsibility for the entire life cycle.

The analogy with the professional profile of the university-trained historian
makes this more general: who hires a historian? The question is as wrongly posed
as with the programmer. What is sought is not an average subject but the specific
ability connected with it: to interpret connections, check sources, establish
context and provide orientation. My assessment is that humanity thrives on
specialisation; but AI shifts which specialisation is scarce.

My experience is that activities beyond utility retain space. Ready-made meals
can be bought; nevertheless many people cook out of passion. The same applies to
science, programming or history: part of the activity remains because it is
intrinsically motivated. Passion is what matters. It remains. I myself am
a passionate programmer: I have written at least 100,000 lines each in C/C++ and
in Java, out of joy in automation and algorithmic thinking -- not because it was
a duty. This joy is both profession and hobby for me.
I have always used libraries to speed up work, as well as high-level languages
and not only assembler. AI enables me to accelerate this work further and to
concentrate on the design of solutions. This shifts my way of working and also
brings exhaustion with it: the design processes are considerably more demanding
than coding simple routines. That is why I cannot reject AI as a tool similarly that I do not reject programming languages in favor of Assembler.

\begin{keypoints}
\small
\begin{itemize}[leftmargin=1.2em,itemsep=0.15em,topsep=0.2em]
  \item \textbf{Pattern:} technology replaces routines, extends room for action
        and shifts competences; but it does not replace judgement.
  \item \textbf{Backlog:} only 32\,\% of companies see themselves as digital
        leaders, 73\,\% see market share lost; AI can help catch up, but only
        with data, processes and responsibility.
  \item \textbf{Shift:} value creation migrates from execution to questions,
        data and model choice, evaluation and responsibility.
  \item \textbf{Role:} solution engineers build concrete solutions with AI and
        take responsibility for production systems; outsourcing separates work,
        not responsibility.
  \item \textbf{Limit:} acceleration displaces routine but does not replace
        expertise; judgement remains the basis.
\end{itemize}
\end{keypoints}

\section{What Remains Despite Automation}

\subsection{Physical Work and Economic Viability}

Automation is not only a question of technical feasibility but also of economic
viability, and the costs are unequally distributed. A large part of mid-level
cognitive work can today be done with AI tools at very low marginal cost: a text,
a summary, a standard program are produced in seconds. Automating physical work,
by contrast, requires hardware, integration, maintenance and safety; its
automation is more capital-intensive and, in my assessment, will take longer. The
International Federation of Robotics reports five million industrial robots in
factories for 2025 for the first time \cite{ifr}; even there, however, it is
economic viability that decides, not technical possibility.

An example from practice that I understand above all as an illustration: in
highly automated Amazon fulfilment centres the share of staff per shipment has
fallen, but the centres do not function without people -- often because human
labour remains more flexible and cheaper for certain tasks.
\footnote{As an illustration; a robust quantification of the staff share is not
available here.} The example shows that automation does not automatically replace
physical work. Because automation is more expensive and slower there,
this field remains labour-intensive for longer.

Yet automation does not reduce the need for skill. A tool is only as good as the
person who guides it: a carpenter can build beautiful furniture with a carving
knife; with modern machines he builds it faster and in larger pieces and series.
The machine does not replace his skill, it raises it to another level: whoever
operates it must understand material, tool, measure and risk. The same applies to
AI. It needs specialists who master the tools -- like the craftsperson who knows
their machines and does not just switch them on. Anyone who uses AI must know
what it can do, where it errs and who stands behind the result.

Industrially manufactured furniture is the standard; the hand-carved stool
remains valuable, but it remains a marginal phenomenon -- for people who
appreciate this work and can afford it. In cognitive work something similar is
emerging: what AI delivers in standard quality becomes the norm; the elaborately
developed and checked version retains its value, but it does not carry the market
alone. One difference remains: checking is not a hobby. Anyone who uses AI must
take responsibility for the result, even if it is standard goods.

It does not follow from this that everyone should take up a craft profession. But
it does follow that the university must not treat physical work as an outdated
residual category. It also educates for fields in which physical work remains
central (production, logistics, care and craft), and these fields need academic
education in engineering, occupational safety, ergonomics, automation design and
the shaping of human-machine cooperation. A university that aligns its future
only with cognitive work ignores the fields in which its graduates work and the
research questions that arise from physical work.

\subsection{Common Sense as an Educational Goal}

Much more important is the ability to think on a large scale and to check
plausibility. A thought experiment: if a sweet costs 215 euros in the supermarket,
something is wrong -- not because one could not calculate the price, but because
common sense sounds the alarm. This ability to place orders of magnitude, costs,
risks and consequences must be trained. It is a core competence of academic
education.

The challenges are not new. I described in the previous chapter how tools take
over routines and shift competences. For education what is decisive is that the
tools take over the routine but not the understanding. Even if AI solves the
maths problem at the push of a button, the human must understand what they are
doing; even if AI can read texts, every human must learn to read -- not because
reading is technically difficult, but because it enables them to open up
connections. These foundations remain important even when tools can take them
over.

My assessment is that AI brings something new, but the old questions remain:
What is plausible? What is responsible? What is the purpose? The university
should therefore not concentrate on working through routine that tools handle
anyway. It must train systems thinking, estimation, source criticism, common
sense and the willingness to take responsibility. That is the prerequisite for
using the new tools with sovereignty, not a backward-looking education.

\begin{keypoints}
\small
\begin{itemize}[leftmargin=1.2em,itemsep=0.15em,topsep=0.2em]
  \item \textbf{Economic viability:} automation does not automatically replace
        physical work; robots are expensive, human labour remains flexible.
  \item \textbf{Mandate:} the university must not treat physical work as a
        residual category; it educates for production, logistics, care and
        craft.
  \item \textbf{Core competence:} placing orders of magnitude, plausibility,
        costs and risks -- common sense as an educational goal.
  \item \textbf{Continuity:} tools take over routines, but understanding and the
        ability to check remain indispensable.
\end{itemize}
\end{keypoints}

\section{Consequences for Teaching}

I formulate the following consequences as a professional assessment. They follow
from the findings and my experience, but they are not empirically tested
statements of effect.

\subsection{From Solving to Asking and Back}

When AI generates answers, the ability to ask good questions becomes more
valuable. What is new about this is less the requirement than the distribution of
work: research has always meant finding a question worth asking, placing it in a
context and deciding with which tool to work on it. What has become easy is the
step in between: executing, calculating and formulating. University teaching must
therefore be oriented more strongly towards problem formulation, the development
of approaches to solutions, model and data choice, and the checking of
assumptions. Students should learn to ask: what is the problem here, really?
Which evidence would answer the question? Which data are missing? Which
alternative would be conceivable? With which approaches can I solve the problem?
That is more demanding in disciplinary terms than working through a prescribed
method and cannot be replaced by general prompt training.

Questioning competence includes the whole, not just the next step. A good
question helps determine what counts as success, which limits the system has,
which side effects an answer would have and who bears them. Anyone who solves
only the task as set, like a drone, cannot judge whether it was the right one.
Clarifying goals, framing and weighing effort against return are therefore part
of education -- and so is the question of who benefits from the result.

Questions without solving remain dependent. Problem-solving competence does not
disappear, it shifts: decomposition into sub-problems, heuristics, modelling,
testing, iterating and the productive handling of errors remain human work,
because AI makes suggestions but does not vouch for whether they hold. Anyone who has
never applied a method, never built a solution themselves and never failed cannot
judge an AI solution either. The university should therefore continue to teach
building -- in the laboratory, in the project, in the analysis -- only with
different tools and shorter loops. This is best learned in one's own, open
projects -- in forms of research-based learning in which question, tool and
checking coincide, rather than in exercises that only test one method.

Problem-solving competence includes the choice of tool. Knowing a repertoire of
methods -- experiment, measurement, simulation, statistics, textual work, AI --
and justifying from the problem which tool fits is something different from
mastering a tool. This includes knowing when a tool is unsuitable: where a
language model is plausibly wrong, where a sample is too small, where a
measurement is more expensive than an estimate. And it includes documenting the
choice -- which model, which version, which assumptions -- so that results remain
verifiable.

The choice includes the calculation behind it: generating is cheap, checking is
expensive. A result that nobody can check is worth nothing, and a tool that
creates a lot of checking effort saves nothing at the end of the day. The same AI
that delivers answers can serve as a counter-voice when framing the question --
not as an authority, but as a counterpart against which one sharpens the draft.

Tools are not neutral in this. They make certain questions workable and others
invisible: someone who asks a language model poses the question differently from
someone who draws a sample. The danger is not only the wrong answer but the
adapted question -- that one asks what the tool is good at, and not what the
problem demands. Tool criticism is therefore part of questioning competence, not
only part of technology assessment.

An objection comes to mind: if AI can generate questions itself, does asking
not also become cheap? My assessment: formulating, yes; selecting, no. Deciding
which question is worth the effort, which one to discard and which to pursue
further remains disciplinarily bound and presupposes expertise. Good questions
arise from knowledge of a field, not from a technique.

\subsection{Critical Thinking and Epistemic Care}

The practice of critical thinking defined in the introduction is not made
obsolete by AI; it becomes central: checking assumptions, weighing evidence,
considering alternatives and revising one's own conclusions. The Wissenschaftsrat
(German Science and Humanities Council) makes intellectual sovereignty the
guiding vision of higher education in times of generative AI
\cite{wissenschaftsrat}. AI output is plausible but not automatically true.
Students must learn to check sources, triangulate results, name uncertainties and
recognise the limits of models. This includes data literacy, statistics, source
criticism and an understanding of how models are trained and where they
systematically fail. The sentence \enquote{an AI output is a suggestion, not a
proof} should be part of the foundations of academic education.

The same attitude entails not excluding AI wholesale. An educated person
excludes no source of knowledge and no foreign opinion; they listen to it and
check it. Anyone who avoids AI on principle confuses judgement with abstinence.
It becomes fruitful as a sparring partner for critical discussion: collecting
objections to one's own position, anticipating counter-arguments, probing the
draft for weaknesses, rehearsing a defence. The benefit, however, depends on
one's own role. One must contradict, ask questions and examine the counter-voice
for its substance; language models tend to agree with their counterpart, and a
partner that only confirms trains nothing. A model also bears no responsibility
and has no interest in the outcome. It complements the critical colleague, it
does not replace her.

\subsection{AI as an Object and Medium of Teaching}

AI competence is not an additional qualification for a few. It needs a common
foundation and disciplinary embedding. The foundation comprises technical
basics, data literacy, data protection, copyright, bias, autonomy and the social
consequences of use. Disciplinary embedding addresses these questions through the
subject matter of the respective discipline. Separate tool training is as
insufficient as the hope that the didactics of every subject will convey the necessary
foundations along the way. Students of medicine, history, computer science or
physics need different approaches, but all of them need the ability to evaluate
AI output and to take responsibility for its use. A ban is the wrong answer: it
pushes use into the hidden and deprives teaching of the opportunity to shape how
it is handled. The right approach is to teach AI systematically, to permit it
where it supports learning and to use it as a critical reflection partner --
after the foundation of understanding has been built. International frameworks
such as that of UNESCO structure these competences into a human-centred
attitude, AI ethics, AI techniques and applications, and AI system design
\cite{unesco}.

Accessibility is also a procurement criterion: AI media that students cannot use
are not neutral infrastructure.

\subsection{Learning Outcomes and Constructive Alignment}

Learning outcomes -- often rendered in German as \emph{Lernziele} -- describe
what students should know and be able to do, not in which format they show it.
The English term is retained in the following because it is established in higher
education didactics. This sounds self-evident but is the decisive difference: a
learning outcome is not \enquote{sit a 90-minute written examination} but
\enquote{analyse a source and justify an interpretation}. The format is the how;
the learning outcome is the what.

Constructive alignment connects three elements: the intended learning outcomes,
the teaching and learning activities and the examination tasks. The three must
fit together so that examinations actually measure what was taught
\cite{biggs}. Bologna made this logic popular: away from inputs and contact hours,
towards outcomes, ECTS workload and qualification frameworks. In practice,
however, this often became a compliance exercise: alignment matrices, module
descriptions, accreditation. That can be useful, but it misses the point when the
examination format is redefined as the learning outcome.

Constructive alignment is therefore not a checklist procedure but a design
question: which evidence do I need in order to see that someone has actually
acquired the competence? And which formats deliver this evidence without also
measuring other, construct-irrelevant abilities?

One design example, not empirically tested: in a master's module on integrated
research environments the learning outcome is: students can document a data-based
workflow in such a way that a third person reproduces it without further
questions. The learning activity is work in an integrated environment with a data
pipeline and documentation. The examination consists of a reproduction audit by
another person, a short reflection report and a defence. What is assessed is
reproducibility, documentation of assumptions, error analysis and reflection on
limits. Feedback is given after the audit and before the defence, so that
students can work on the difference between intended and actual reproducibility.
The same outcome could also be shown in a written analysis or an oral
examination; the format is the evidence path, not the learning outcome.

\subsection{Product and Process: Examining with Multiple Evidence Paths}

Examinations that assess only the finished product are partly devalued by AI. The
answer must not consist in blanket surveillance. It must give greater weight to
the process: drafts, intermediate stages, oral defence, reflective portfolios,
project work and the justification of decisions. Product and process are not
opposites in this. An artefact convinces only if its genesis and justification are
traceable. Good examinations thus become not \enquote{AI-proof} but
\enquote{AI-reflective}: they make visible whether students understand what they
are doing, why they are doing it and where the limits of their approach lie. One
criterion is transfer: competence shows in tasks that do not follow the pattern
of the exercise. Anyone who only repeats what was practised in the course has
learned the answer, not the question.

At the same time, every examination format creates barriers. Time pressure, oral
presentations, writing on screen, laboratory practice, group work or camera
surveillance can disadvantage people with physical, sensory, chronic or mental
impairments. Caring responsibilities, language barriers and examination anxiety
also create barriers. Then what is measured is not competence but the ability to
adapt to a particular format -- construct-irrelevant variance. Reasonable
adjustments therefore change the how, not the what: they do not lower standards,
they remove construct-irrelevant barriers \cite{unbrk}. The procedure must be
regulated at the respective institution: application, deadline, evidence,
responsibility and documentation. Standard alternatives should be defined in
advance so that not every affected person has to negotiate individually.
Confidentiality must be ensured; examination regulations and state law frame the
procedure. Standardised reasonable adjustments can create predictability but must
not be misunderstood as a one-size-fits-all solution. What is decisive is that the
examination measures the same competence and not the ability to operate a
particular format.

This is where construct validity is decided. For some outcomes the performance
itself is the learning outcome -- an operation, a laboratory experiment, a
consultation. Then the how belongs to the what. For many cognitive outcomes, by
contrast, the format is interchangeable: someone who can analyse a source can
possibly show this in writing, orally or in a project. That is a disciplinary
assumption to be examined, not an automatism. The same applies to judgement
itself: it can only be examined through traces of performance -- justifications,
discarded alternatives, error analyses -- and remains contested in terms of
construct validity. Learning success is therefore not directly measurable but only
indirectly inferable.
Higher education institutions should offer several access routes, communicate
clear criteria, allow assistive technologies and flexible time, and not make
surveillance the default. Accessibility is a design principle, not a retrospective
reasonable adjustment.

Multiple evidence is not cost-neutral. More examination forms mean more
organisation, more assessment effort and higher demands on comparability.
Examination law, documentation, legal protection, inter-rater agreement,
calibration and staff must be considered. A paper on judgement should not pretend
that these costs can be defined away by a new examination format.

For AI this means: process and defence formats can be more valid than purely
product-based examinations, but they must themselves be designed accessibly.
Otherwise one AI problem is replaced by an access problem.

\subsection{Disciplinary Boundaries and General Education}

The separation between STEM and the humanities is becoming more porous without
being dissolved. General education in this context means the ability to place
disciplinary knowledge in larger contexts -- not arbitrariness. This includes
writing and argumentation as well as statistics, history of science and ethics.

\subsection{Teachers and Teaching Culture}

The necessary change is not solely the task of individual teachers. It needs
time, further training, didactic support and recognition. Coaching, process
support and the assessment of portfolios are new tasks. They need qualification,
time and credit towards the teaching load; otherwise an invisible additional
burden arises that endangers quality and participation. Teachers must be able to
try out AI in their disciplines without every innovation being organised as
individual commitment. This requires a teaching culture that allows experiments,
understands mistakes as learning opportunities and makes didactic innovation
visible.

Table~\ref{tab:verschiebungen} summarises the central shifts.

\begin{table}[htbp]
\centering
\small
\begin{tabular}{>{\raggedright\arraybackslash}p{3.1cm}>{\raggedright\arraybackslash}p{5.2cm}>{\raggedright\arraybackslash}p{5.4cm}}
\toprule
\textbf{Dimension} & \textbf{Previously} & \textbf{In future}\\
\midrule
Learning outcomes & mastery of material & questioning and problem-solving competence, judgement\\
Examination & finished product & product and process, \mbox{multiple evidence paths}\\
Access & one-size-fits-all format & accessible diversity\\
Curriculum & separate AI module & common foundation plus \mbox{disciplinary embedding}\\
Disciplines & separate responsibilities & integrated perspectives\\
Teachers & transmission of knowledge & learning support and feedback\\
Governance & individual practice & institutional rules\\
\bottomrule
\end{tabular}
\caption{Shifts in university teaching}
\label{tab:verschiebungen}
\end{table}
\FloatBarrier

\begin{keypoints}
\small
\begin{itemize}[leftmargin=1.2em,itemsep=0.15em,topsep=0.2em]
  \item \textbf{Asking and solving:} problem formulation, choice of model, data
        and tool, problem-solving competence, checking of assumptions.
  \item \textbf{Epistemic care:} an AI output is a suggestion, not a proof;
        check sources, triangulate, recognise limits -- and use AI as a
        counter-voice, not as an authority.
  \item \textbf{Alignment:} learning outcomes describe the what, examination
        formats only the how.
  \item \textbf{Examining and teaching:} connect product and process, design
        several evidence paths accessibly, test transfer, relieve teachers.
\end{itemize}
\end{keypoints}

\section{The Higher Education Institution as an Organisation}

The following sections change perspective: from teaching practice to the higher
education institution as an organisation.

\subsection{Higher Education Institutions as Organisations in Transition}

The empirical situation shows a gap between use and institutional response.
According to CHE, in the winter semester 2025/26, 47\,\% of surveyed students of
economics and law used AI daily and four out of five at least weekly; the survey
covers 28,584 students at 194 German and eight Austrian higher education
institutions \cite{che}. At the same time, students rate their institutions'
offerings for acquiring AI competences on average only 3.3 out of 5 stars;
70\,\% would like clear rules for the ethical handling and protection of personal
data \cite{che}. For this group of subjects AI is not a marginal phenomenon but
everyday life.

The HFD AI Monitor 2025 complements this student perspective with the
institutional one. The survey covered teaching and learning centres at public universities and
universities of applied sciences (n = 93, response rate
54\,\%). 15\,\% of the institutions surveyed report that their own institution
has an AI strategy; a further 50\,\% are preparing one. 97\,\% deal with AI in
examinations, but only 43\,\% report adapted examination regulations; 96\,\% offer
workshops for teachers; 77\,\% address access to AI tools that complies with data
protection. Resource consumption and sustainability are discussed at just under half
of the institutions; only 10\,\% report that offsetting AI's environmental impacts
is on the strategic agenda. Students are rarely involved in strategic decisions
\cite{hfd}. The survey reflects the perspective of teaching and learning support units; it is not a representative picture of all higher education
institutions.

The Wissenschaftsrat adds a long-term perspective to this institutional view: in
\emph{Wissenschaft in Deutschland -- Perspektiven bis 2040} it describes AI as a
base technology that changes competence profiles, infrastructure and task
definitions. One of its scenarios -- \emph{Die instrumentalisierte Wissenschaft} --
warns of a science dominated by tech corporations in which efficiency is measured
by staff cuts. For teaching, the report outlines how to rebalance the relationship
between AI-supported self-study and personal supervision and how to anchor future
teaching-learning models in learning groups and personal supervision
\cite{wissenschaftsrat2040}. The European Commission frames the same task in its
action plan for the AI continent: Europe must catch up in computing
infrastructure, data, AI competences and model development in order to hold its
own in the global race. The EU sees a competitive advantage in the single rulebook
of the internal market, including the AI Regulation \cite{aicontinent}.

For higher education institutions this follows an organisational task. It is not
enough to provide a licence for a chatbot. Curricula, examination regulations,
further training of teachers, data protection, copyright and technical
infrastructure must fit together. For examinations the legal framework is narrower
than the debate usually assumes: the AI Regulation lists systems that assess
learning outcomes in Annex~III as high-risk \cite{euaiact}, and the General Data
Protection Regulation (GDPR) sets narrow limits on automated individual decisions
(Art.~22). The classification must be examined case by case and belongs in the
examination regulations, not in a footnote. The institution thus becomes a
learning organisation itself: it must enable experiments, ensure quality and
develop rules without stifling innovation.

The organisational task includes technological sovereignty. This does not mean
autarky but the ability to understand AI services, operate them in-house, adapt
them and, if necessary, replace them. A higher education institution that buys AI
only as a licensed product and neither understands nor helps shape the technology
remains a user of someone else's roadmap: it decides neither on prices nor on
data flows, model changes or the end of a service.
It becomes sovereign only when it does not restrict itself to the role of customer
-- builds its own tools on the available technology stack, helps shape interfaces
and standards and develops jointly with providers or alliances instead of merely
consuming. Anyone who can operate, adapt and check the tools themselves can also
cancel them; that is the practical test of independence.

This requires partners through whom competence grows. An AI service centre like
KISSKI not only provides computing time and open interfaces but enables higher
education institutions to operate, adapt and evaluate the tools themselves -- an
empowerment that does not create dependence but puts them in a position to make
their own decisions. The choice of tools is not a purely procurement question:
licences, dependence on providers, data protection and energy consumption bind the
institution for longer than the next model generation.

\subsection{Adaptation as a Shared Task}

No one has to bear alone the anxieties that the change triggers; I am convinced
that we can adapt. But adaptation is not a matter of course: it does not happen by
itself and not equally for everyone. If it is not actively shaped, the burdens are
distributed unequally, and those with the fewest resources bear them first. A
higher education institution that only issues rules without organising exchange
leaves adaptation to the individual. That is why it needs places where information
and experience are shared, as well as events that carry the topic into the
institution. Adaptation thus becomes a design task: it needs rules, resources and
opportunities to talk about anxieties, expectations and experiences.

A code of conduct is the appropriate format for this: it describes for students
why and how they learn, and for teachers how they teach and support. It is not a
list of prohibitions but an agreement about expectations; transparency is the
prerequisite. Expectations are named, not presupposed, and a regulation governs
disclosure and consequences.

\subsection{Critical Objections}

The institutional perspective would be incomplete without critical voices. In a
widely noted essay Ronald Purser argues that AI in higher education is not only a
pedagogical tool but part of a commodification: partnerships with AI providers can
go hand in hand with budget cuts, job cuts and the reinterpretation of teaching as
an efficiency problem; students would become test subjects, teachers executors of
a rationalisation \cite{purser}. This objection must be taken seriously because it
raises the question of power: who benefits from the integration, and who bears the
costs?

A second objection concerns examination practice. Classical plagiarism detection
falls short with AI texts: it looks for matches with sources, not for missing
understanding. For AI-generated texts it is therefore unsuitable as a quality
assurance instrument; it can still uncover source plagiarism. AI detectors are
supposed to close this gap but are not a reliable solution. A systematic test of
twelve public and two commercial detectors -- including Turnitin and
PlagiarismCheck -- concludes that the tools are neither accurate nor reliable;
they tend to classify AI texts as human, and obfuscation techniques worsen
detection further \cite{weberwulff}. A study in \emph{Patterns} also shows that
GPT detectors systematically disadvantage non-native authors \cite{liang}.
Instead of abolishing examinations, one should design them so that understanding,
process and defence become visible -- that is, precisely the formats this paper
recommends.

A third objection is directed at the university itself. Ian Richardson argues
that it is a weak defence to hold AI responsible for the loss of critical thinking
when higher education institutions have for years avoided a robust measurement of
this thinking \cite{richardson}. The university must not merely invoke judgement
but must teach and examine it. This objection hits the core of this paper: the
demand for judgement is only credible if it is reflected in curricula,
examinations and teaching practice.

\begin{keypoints}
\small
\begin{itemize}[leftmargin=1.2em,itemsep=0.15em,topsep=0.2em]
  \item \textbf{Gap:} AI is everyday life in the subjects surveyed; only 15\,\% of
        institutions have a strategy, 43\,\% adapted examination regulations.
  \item \textbf{Task:} the institution becomes a learning organisation; a chatbot
        licence is not enough.
  \item \textbf{Technological sovereignty:} operate and help shape tools oneself,
        build competence with partners such as KISSKI.
  \item \textbf{Participation:} adaptation needs rules, resources and exchange,
        otherwise the weakest bear the burden.
  \item \textbf{Objections:} commodification, unreliable detectors and the duty to
        actually teach and examine judgement.
\end{itemize}
\end{keypoints}

\section{Integrated Science Environments and the Transformation of the Computer}

The following sketch is a concept, not an empirical stocktaking. The
transformation of the computer can be illustrated with a pop-cultural reference:
in \emph{Star Trek} the sentence \enquote{Computer, analyse sample X} suffices, and
the system carries out the analysis. The computer knows data, devices, models and
workflow; the doctor or scientist does not have to explain how the analysis works
technically. That is not an exact forecast but a good description of the
direction: the interface becomes more natural, the environment more integrated,
and attention shifts from the \emph{how} to the \emph{what}.

The laboratory notebook becomes an integrated environment in this perspective. It
connects data, devices, models, computing resources and documentation in one
workflow. The scientist formulates the question, chooses the method and evaluates
the result; the environment handles the handoffs, reproducibility and
traceability. \emph{Integrated Science Environments} are thus more than just more
efficient software: they change the division of labour in research.

For teaching this has a clear consequence: students should work in integrated
environments, not only in isolated individual tools. They must learn to understand
data flows, document assumptions and make results reproducible. At the same time
the integrated environment must not become a black box. Anyone who only presses
the button has not understood what happens. The university must therefore convey
both: the productive use of integrated systems and the ability to recognise their
preconditions, limits and sources of error.

\subsection{Division of Labour in the Research Group}

The question of what can be delegated to AI is often posed as a question of
routine and non-routine. For research this distinction falls short. A number of
concrete activities are delegable: literature research and its synthesis, writing
analysis code, preparing data, standard statistical procedures, first drafts of
texts and protocols. In these tasks AI is fast and is getting faster. The
boundary, however, does not run between these tasks and the \enquote{higher}
questions but right through experimental design.

An experimental design emerges in conversation: which assumptions are viable?
Which confounding variable is controlled, which remains open? Which measured
variable maps the question, which alternative would be cheaper? In the past this
discussion was a place where professors, postdocs and doctoral researchers jointly
developed judgement -- as the core of scientific training, not as a side effect.
When a model generates design proposals, the role of those involved shifts:
professors design less often and check more often; postdocs review; doctoral
researchers see less of the process they are supposed to learn from. Krenn
describes the culmination: AI designs experiments whose results can be checked but
whose mode of action nobody understands any more \cite{krenn}. That is not a
distant scenario but the continuation of a delegation that begins with code and
ends with design.

The relief is real. But it has a price that this paper must name, because it makes
judgement its educational goal. Judgement arises through one's own designing,
checking and failing, not through following finished proposals. Anyone who has
never been responsible for a design can only check an AI-generated design for
plausibility. The reviewer role that I attribute to doctoral researchers and
postdocs in the forecast presupposes precisely the experience that threatens to be
lost through delegation. Human-in-the-loop then remains a formality: the human is
in the process but no longer in the matter. My assessment is that this is the most
important goal conflict of the coming years -- more important than the question of
which tool an institution licenses.

Institutionally this yields a criterion that asks about the chain of
justification, not about the amount delegated. Delegation is relief only if the
question, the assumptions, the alternatives and the responsibility stay in the
house. For qualification this means cutting doctoral and postdoc structures
differently: documenting one's own design decisions, rejecting AI proposals with
reasons and defending error analyses. The incentive structure works against this.
Appointments, third-party funding and publication numbers reward output, not
judgement; a group that delegates more publishes more and possibly educates less.
Without counter-steering, productive research arises that lacks the next
generation of reviewers.

\subsection{AI as a Research Partner in Mathematics}

The development is already visible. In September 2026 OpenAI reported a
contribution to the Navier-Stokes Millennium Problem; a specialist article then
classified the result and showed that it cannot readily be generalised
\cite{spektrum}. In October 2026 OpenAI reported that an internal model had
refuted the Exponential Time Hypothesis, a decades-old assumption of theoretical
computer science \cite{newscientist}. In the same month OpenAI published, by its
own account, 722 manuscripts from 372 result families; 235 families refer to Lean,
162 papers have a formalised main result, but no paper is peer-reviewed
\cite{openaimath}. On 20 November 2026 the Anthropic mathematician Levent Alpöge
reported that he had found a proof of the Riemann Hypothesis with the model Claude
\cite{riemann}. Independent reviewers confirmed the Lean formalisation a few days
later; the written-out version and recognition under the rules of the Clay
Institute are still pending \cite{riemannpruefung}.

The publication of the manuscripts triggered not only a debate about copyright but
also existential worries: early-career researchers report that publication output
loses value as an application criterion when answers are available at the push of
a button; at the same time concern about dependence on a few providers grows
\cite{tazmath}. More than a thousand mathematicians have joined the Association
for Human Mathematics, whose members commit not to cooperate with AI companies and
not to produce AI texts \cite{tazmath}.

These examples show both: AI can deliver independent contributions that must be
checked by experts; and the speed of production exceeds the speed of scientific
quality assurance. For teaching it follows that students must not only reproduce
results but check proofs, classify formal verification and recognise the limits of
models. The research partner AI does not replace the scientific community -- it
changes its division of labour.

\begin{keypoints}
\small
\begin{itemize}[leftmargin=1.2em,itemsep=0.15em,topsep=0.2em]
  \item \textbf{Direction:} the computer becomes an integrated environment;
        attention shifts from the how to the what.
  \item \textbf{Delegation:} research, code, data and first drafts are delegable;
        the boundary runs right through experimental design.
  \item \textbf{Qualification:} judgement arises through one's own designing and
        checking; otherwise human-in-the-loop becomes a formality.
  \item \textbf{Research partner:} AI changes the division of labour, does not
        replace the community; the speed of production exceeds quality assurance.
\end{itemize}
\end{keypoints}

\section{Sustainability}

Sustainability is more than an energy balance. It encompasses ecological
resources, economic viability and social participation. For AI this means: it is
not enough to measure the electricity consumption of a data centre; what matters
is which service is provided with which resources, who benefits from it and which
effects the system produces overall.

\subsection{The Comparison with Humans}

Primary energy consumption per capita in Germany is about
\SI{130}{GJ}\footnote{The AGEB gives \SI{127.3}{GJ} (observed) and
\SI{132.7}{GJ} (temperature-adjusted) for 2025; here a rounded \SI{130}{GJ} is
used.} per year, which corresponds to an average power of around \SI{4.1}{kW}
\cite{ageb}. At an assumed energy demand of \SI{42}{kJ} per
AI query\footnote{The assumptions of \SI{42}{kJ} per query and \SI{7}{kW} per
example node come from an example calculation at the GWDG; they are not
literature values.}, \SI{130}{GJ} corresponds to about 3.1 million queries per
year
-- or to an always-on agent that executes one query every ten seconds for one
person. An example node with four GPUs requires about \SI{7}{kW} according to this
example calculation; for training a large model the Soofi paper states
253,000 GPUh \cite{soofi}; at about \SI{1.75}{kW} per GPU this yields roughly
\SI{1600}{GJ}. That is my own calculation, not a figure from the source.

From this calculation it does not follow that AI is more sustainable overall than
human labour. It compares the total annual primary energy consumption of a person
-- including housing, food and transport -- with the operating energy of a single
query. That is not a comparison with the same functional unit. For a robust
comparison one would have to consider the same task with the same system
boundaries: for AI including hardware, cooling, grid losses and disposal, for
humans including the energy expenditure for the same activity. AI can be
energetically favourable for individual cognitive tasks; whether it is in the
overall system depends on model, hardware, electricity mix, utilisation and
rebound.

\subsection{Efficiency and Rebound}

The IEA shows both sides: on the one hand, energy consumption per AI task is
falling rapidly; on the other, electricity demand from data centres rose by
17\,\% in 2025 and could double by 2030, and even triple for AI-focused data
centres \cite{iea}. Efficiency gains can therefore be overcompensated by more
users, more agents and new applications -- a rebound effect. At the same time AI
can itself contribute to sustainability: the IEA names savings of 3 to 10 per cent
in energy costs in energy-intensive industries \cite{iea}. What is decisive is
whether AI substitutes energy-intensive processes or generates additional demand.

\subsection{Sustainability Criteria}

For the university this follows a design mandate. AI use must:
\begin{itemize}[leftmargin=1.5em,itemsep=0.15em]
  \item be \textbf{efficient}: per task, over the lifetime of the hardware and
        across the entire workflow;
  \item be \textbf{demand-driven}: not every task needs the largest model;
  \item be \textbf{transparent}: energy, water and emissions must be measurable
        and reported;
  \item be \textbf{regenerative}: procurement and operation must be aligned with
        renewable energies;
  \item be \textbf{socially responsible}: working conditions, access and
        concentration of power are part of the balance.
\end{itemize}
Sustainability is thus a criterion for the design of AI in research and teaching,
not a downstream efficiency topic.

\begin{keypoints}
\small
\begin{itemize}[leftmargin=1.2em,itemsep=0.15em,topsep=0.2em]
  \item \textbf{Breadth:} sustainability encompasses energy, resources and social
        participation, not only electricity consumption.
  \item \textbf{Comparison:} the human comparison has no equal functional unit;
        AI can be cheaper for individual tasks, but not in the overall system.
  \item \textbf{Rebound:} efficiency per task falls, electricity demand rises.
  \item \textbf{Criteria:} efficient, demand-driven, transparent, regenerative and
        socially responsible.
\end{itemize}
\end{keypoints}

\section{Three Scenarios and a Personal Forecast}

\begin{figure}[htbp]
\centering
\includegraphics[width=0.92\textwidth]{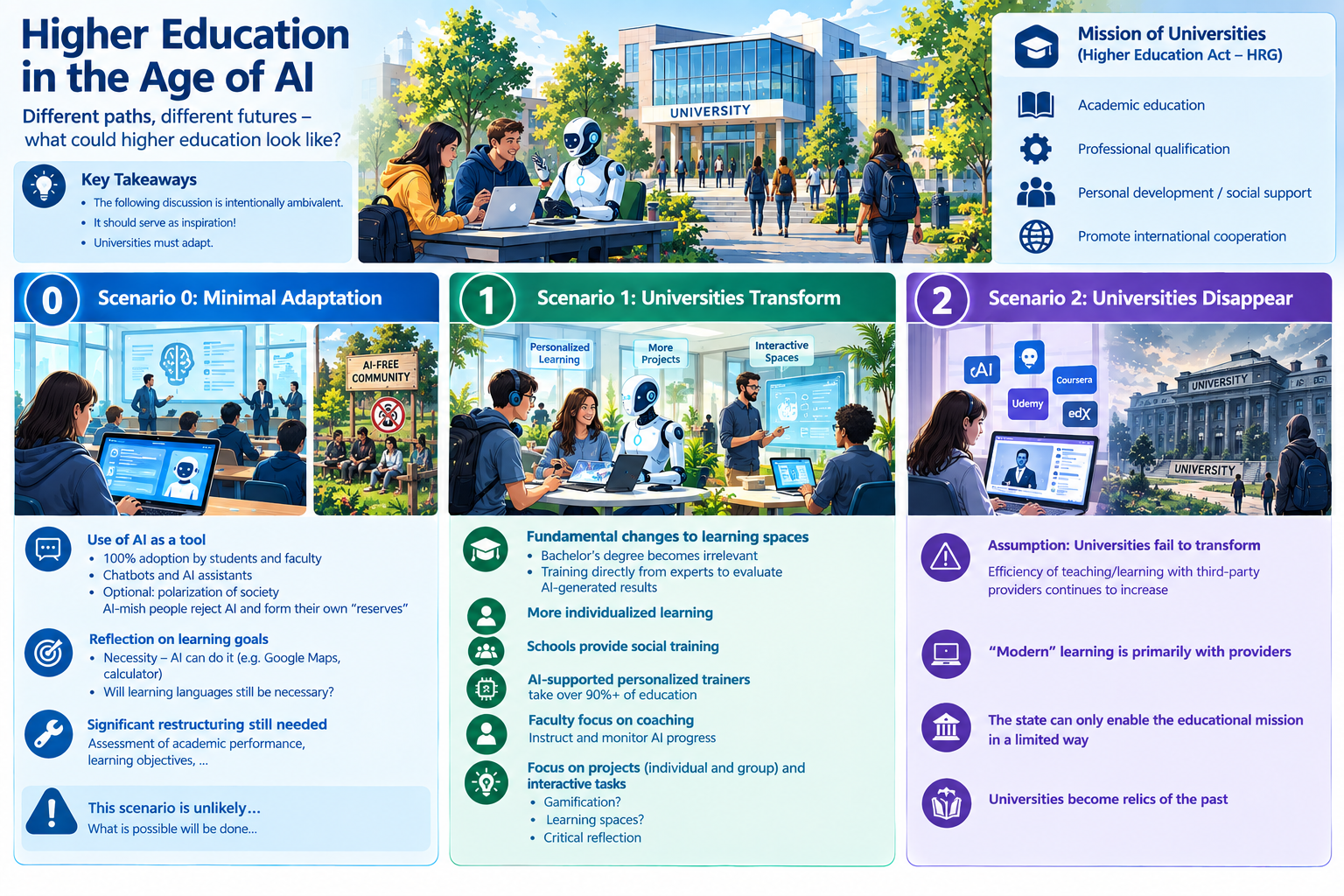}\\[0.4em]
\caption{AI-generated illustration of the three scenarios. The text version in
the image serves as an illustration; the authoritative version is the corrected
one in this section and in Table~\ref{tab:szenarien}.}
\label{fig:szenarien}
\end{figure}

The future of the university is not determined. The following three scenarios are
my own figures of thought. They are not predictions of an exact state but spaces
for thought. They help to make directions, assumptions and the costs of inaction
visible. My forecast horizon is about five to ten years. The yardstick is the
tasks under §~2 HRG: among others, academic education, professional
qualification, social support and international cooperation \cite{hrg}; the state higher
education laws concretise this. Figure~\ref{fig:szenarien} shows the three
scenarios in overview.

\FloatBarrier

\paragraph{Scenario 0: Minimal adaptation.}
AI is integrated as a tool into existing processes without changing the basic
structure of the institution. Learning outcomes and examinations are adjusted but
not rethought. At its core this is the status quo: not a scenario of change but
the continuation of the existing. Some expect that this is how it will come about,
because institutions only move when the pressure is great enough; others want to
ban AI or keep it out of teaching. Both amount to the same thing. A ban pushes use
into the hidden, hits the honest and gives away the shaping; it does not lead out
of this scenario but cements it. It is convenient nevertheless, and attractive for
institutions seeking quick relief. Its risk lies in isolated tool training:
students learn how to use applications but not the ability to judge results,
recognise limits and take responsibility. The status quo is also not stable: those
who do nothing leave adaptation to individuals and providers.

\paragraph{Scenario 1: Higher education institutions transform themselves.}
The institution changes its learning culture: individual learning, coaching,
projects, gamification, critical reflection and integrated learning spaces.
AI trainers take over a large part of knowledge transmission; teachers become
coaches and mentors. In this culmination the bachelor's degree loses importance
for simple tasks, because experts educate more directly and learning paths become
more flexible. The question is polemical, but it has a point: who still hires a
bachelor's graduate when AI delivers the standard answer at least as well? The
answer is not that fewer graduates are needed, but that their tasks shift: less
executing, more framing, checking and taking responsibility. The bachelor's degree
remains, but it no longer demonstrates the ability to complete standard tasks, but
the ability to judge them and stand behind them. The time required per solution
can fall and productivity rise; the remaining tasks demand more expertise, and
the division of labour shifts instead of disappearing.
This scenario corresponds in its thrust to the paper's recommendations but goes
beyond them; it places high demands on resources, governance and the
institution's ability to ensure quality.

\paragraph{Scenario 2: Higher education institutions disappear.}
The institution does not achieve the transformation. Third-party providers become
more effective, modern learning offerings take place primarily with them, and the
state can only fulfil its educational mandate to a limited extent. Higher
education institutions become relics of the past. This scenario is the risk foil:
it shows what is at stake if the university does not fulfil its shaping role --
quality, access and public responsibility.

Table~\ref{tab:szenarien} summarises the scenarios.

\begin{table}[htbp]
\centering
\small
\begin{tabularx}{\textwidth}{>{\raggedright\arraybackslash}p{2.7cm}>{\raggedright\arraybackslash}X>{\raggedright\arraybackslash}X>{\raggedright\arraybackslash}X}
\toprule
\textbf{Scenario} & \textbf{Basic logic} & \textbf{Risk} & \textbf{Consequence for teaching}\\
\midrule
Minimal adaptation & status quo: AI as a tool, existing structures & tool training, loss of relevance & adjusted learning outcomes and examinations\\
Transformation & individual learning, coaching, project-oriented formats & resource, governance and overload risks & judgement, reflection, integrated learning environments\\
Disappearance & takeover of learning by third-party providers & loss of quality, access and legitimacy & outsourcing of teaching, loss of the shaping role\\
\bottomrule
\end{tabularx}
\caption{Three scenarios for the university}
\label{tab:szenarien}
\end{table}
\FloatBarrier

Running across the three scenarios is a risk that I do not treat as a separate
scenario: provider dependence. Transformation can succeed and nevertheless lead
institutions to bind learning infrastructure, data and examination data to a few
commercial providers. Then speed and quality rise, but sovereignty and room for
shaping fall. This risk affects Scenario 1 just as much as Scenario 0; it is a
condition of transformation, not a fourth state.

\subsection{Experience, Assessment, Forecast}\label{sec:prognose}

\noindent\textit{This section contains my experience, my assessment and my
forecast. Historical and empirical statements are cited; the forecasts are
formulated conditionally and tied to assumptions.}

I separate experience, assessment and forecast in the following. Nobody knows
exactly how AI, higher education institutions and labour markets will develop in
the coming years. In my work at KISSKI/GWDG with researchers, students and AI
infrastructures I see at the same time the great productivity, the uncertainty
about roles and the search for orientation. My experience is that AI becomes
productive where clear questions, good data and the revision of the processes
themselves are in the foreground -- and that it fails where processes remain
unclear or where AI is merely to be integrated into existing processes.

The Brookings article by Michael J. Ahn recalls that the university was long an
institution of the few: the medieval university as a guild of teachers and
learners, the \emph{disputatio} as a central exercise, small communities and the
training of clergy and jurists. The industrial mass university with standardised
curricula and lectures, by contrast, is a comparatively young invention. I expect
that AI will further undermine the monopoly of this mass university in knowledge
transmission, because content and explanations are available at any time; at the
same time it makes the older formative logic visible again \cite{brookings}.

My pointed forecast is (under the assumptions named below):
\begin{enumerate}[leftmargin=1.5em,itemsep=0.15em]
  \item I consider Scenario 1 the most plausible path -- not the certain one. This
        is an expectation about the direction, not a prediction of an exact state.
  \item The mass university can no longer be taken for granted. I expect a decline in demand
        for the classical course of study as a mere career entry, not necessarily
        a decline in the total number of students. Studying will be sought more
        strongly as education, research and passion. This increases the pressure
        on tuition-free and socially accessible offerings.
  \item For many, the later profession will be less directly coupled to the
        subject studied.
  \item Routine programming activities come under greater pressure than developer
        roles that design, check and take responsibility for systems. The reason
        is not that programming disappears, but that its execution becomes faster
        and scarcity shifts towards understanding, architecture and
        responsibility.
  \item I expect master's students to work with AI tools as a matter of course and
        to check results on the basis of disciplinary intuition and judgement.
  \item Doctoral researchers and postdocs will increasingly become reviewers,
        quality assurers and experts for high-risk decisions.
  \item The university returns in part to small groups: seminars, projects and
        disputations gain weight; the classical lecture loses its leading function
        but does not disappear everywhere.
\end{enumerate}

The forecast rests on three assumptions: (1) AI capabilities improve gradually
without fully replacing scientific judgement. (2) Higher education institutions
retain political room for shaping and finance supervision. (3) Employers continue
to value competence credentials, but not exclusively formal degrees. Observable
indicators would be the share of programme-related AI competences, the ratio of
product and process examinations, the supervision ratio, the demand for short
formats and the degree of provider dependence. If these indicators point in
another direction, the forecast must be revised.

The university sketched here is designed for small groups and intensive
supervision and is therefore structurally expensive. Whether it has a socially
exclusive effect depends on admission and funding policy and would have to be
examined empirically. Without tuition-free access, sufficient supervision,
targeted support and accessible formats, social closure threatens. Under §~2
para.~4 HRG, higher education institutions participate in social support and must
protect students with disabilities from discrimination \cite{hrg}; a small-group
university must actively secure this support and participation mandate. The
Wissenschaftsrat emphasises the institution as a social learning place: education
arises essentially through interaction, dissent and community; AI must not
displace this space \cite[p.~55]{wissenschaftsrat}.

I expect at the same time that pressure from commercial providers will increase
significantly. Duolingo is only the most visible example of a broader market of
AI-supported tutors that no longer address only foreign languages but a broader
range of subjects \cite{duolingo}. In the USA some institutions -- for example
Western Governors University and Southern New Hampshire University -- already
rely on competence-based models; providers such as Google Career Certificates
offer short, job-oriented certificates outside the higher education system
\cite{brookings}. Internationally, providers with AI-supported courses are
emerging that have their own degree-awarding powers \cite{the}. Are universities
therefore becoming certification bodies \cite{fortunecred}? I consider this a
realistic danger -- not a foregone conclusion. The institution loses when it does
not define its distinctive feature in character formation, judgement and
responsibility.

The demand for modern learning formats such as Duolingo is no coincidence: these
formats promise fast, small-scale and immediately applicable learning. Why should
someone study for five years when they can be in the labour market in two --
especially in a world of work that is changing quickly? I expect that modularised,
shorter educational pathways and portable competence credentials will gain
strongly in importance. The university will have to respond to this without
reducing itself to app logic.

I deliberately sharpen the point here. Nobody knows whether it will turn out this
way. But I consider the direction more likely than standstill: the university that
merely administers content loses its raison d'être. The university that shapes
judgement, relationship and responsibility wins it back. I consider Scenario 0 a
transitional phenomenon; Scenario 2 remains the risk if the transformation is
missed. I also expect that physical work will be preserved for the foreseeable
future, because automation is not only a technical but also an economic question.
The current transformation seems unusually fast to me. Humans are adaptable -- but
adaptation alone is not enough.

\begin{keypoints}
\small
\begin{itemize}[leftmargin=1.2em,itemsep=0.15em,topsep=0.2em]
  \item \textbf{Scenarios:} minimal adaptation as the status quo, transformation,
        disappearance; Scenario 1 is the most plausible path, Scenario 2 the risk
        foil.
  \item \textbf{Cross-cutting:} provider dependence threatens sovereignty and room
        for shaping.
  \item \textbf{Forecast:} studying becomes more strongly education; routine
        programming comes under pressure; doctoral researchers and postdocs become
        reviewers; small groups gain.
  \item \textbf{Reservation:} assumptions and indicators are named; social closure
        must be actively prevented.
\end{itemize}
\end{keypoints}

\section{Limits of the Argument}

The present argument has limits:
\begin{itemize}[leftmargin=1.5em,itemsep=0.15em]
  \item The scenarios and the personal forecast are figures of thought, not
        empirically validated predictions.
  \item The empirical basis is selective; it relies on a few studies and does not
        replace a systematic literature review.
  \item Judgement and learning success can only be measured indirectly; the
        recommendations are normative, and their effect is not evaluated in this
        paper.
  \item The sustainability calculation is an order of magnitude, not a life-cycle
        assessment: production, water, disposal and rebound are not fully
        captured.
  \item The perspective is focused on public higher education institutions in
        Germany, with an emphasis on research universities; other types of
        institution and countries may differ.
\end{itemize}
The recommendations are normative, not empirically tested.

\section{Conclusion and Recommendations}

The following conclusion describes what, in my view, the university should do. The
university does not face the question of whether it should use AI -- a tool that is
so practically relevant must also be taught. It faces the question of what kind of
education it wants to enable in a world in which AI is ubiquitous. The answer must
not consist in adding individual tool courses. It must lie in a curricular and
institutional shift: from tool competence to judgement, from isolated product
assessment to the connection of product and process, from individual practice to
responsible governance. The scenarios make the alternative visible; provider
dependence is added as a cross-cutting risk.

Six recommendations can be formulated for this. They are ordered by implementation
horizon, not by importance: the first two can be implemented in the short term and
without new infrastructure; the following four need staff, time or their own
infrastructure. The first sets the framework: a code of conduct that applies to
all. Accessibility and sustainability are cross-cutting criteria; they belong in
each of the six recommendations.

\begin{enumerate}[leftmargin=1.5em,itemsep=0.2em]
  \item \textbf{Adopt a code of conduct and enforce clear rules.}
        The code should not prohibit AI but make a shared attitude visible:
        students should understand why and how they learn; teachers how they
        teach and support students. It names the expectations that the university
        and teachers have of students, and the self-understanding from which these
        expectations come -- and what students in turn may expect. Transparency is
        the central value: expectations are clearly named, rules openly
        communicated and decisions kept traceable.

        For this to carry, two instruments are needed: a regulation with legal
        consequences that governs disclosure, citation practice, data and
        procedures, and a non-binding code as a statement of attitude. The
        regulation is adopted by the senate on the basis of state law; the
        examination committee decides, the ombuds office advises. The examination
        regulations determine, in relation to the subject, which tools are
        permitted in which course and in which exercise -- just as a calculator is
        not yet permitted in the first grade. The framework applies
        throughout the institution; the disciplinary design remains with the
        degree programmes.
  \item \textbf{Enable AI: clarify law and access.}\par\noindent
        AI use, reasonable adjustments, standard alternatives and legal protection
        belong in the examination regulations. Access is a question of
        participation: all students need access through the institution, not
        through a private subscription. It can be provided via a campus licence or
        a consortium offering\footnote{For example through the national AI service
        centres.}; free and open providers are to be preferred. An institution that
        relies on small groups and intensive supervision must not displace social
        support and protection against discrimination under §~2 para.~4 HRG
        \cite{hrg}. In my assessment this costs above all coordination and staff,
        not primarily new infrastructure.
  \item \textbf{Place the curriculum on a common foundation.}
        AI competence needs a common foundation and systematic disciplinary
        embedding in all courses, not a separate tool module. The foundation
        comprises data literacy, model criticism, data protection, copyright and
        the consequences of use; the disciplinary embedding addresses the same
        questions through the subject matter of the discipline. AI does not belong in a
        ban but in systematic teaching: tools are permitted where they support
        learning and are used as a critical reflection partner; understanding is built
        first. This is possible in existing modules but costs curriculum work and
        requires qualification.
  \item \textbf{Realign examination formats to connect product and process.}
        Several evidence paths, reproduction audits, defence and portfolios are
        staff-intensive and must be designed accessibly. Pilots need criteria
        defined in advance, at least two independent assessors and an evaluation
        that reports inter-rater agreement, pass rates and a transfer task, not
        satisfaction. If the difference after two semesters remains below the
        threshold set in advance, the recommendation must be revised. With a fixed
        budget, more examination effort comes at the expense of admission
        capacity; this belongs in the capacity and curriculum calculation. The
        integration of formative assessment formats, for example in small groups
        led by tutors, could help to reconcile effort and learning success.
  \item \textbf{Relieve and qualify teachers.}
        Coaching, process support and portfolio assessment need time,
        qualification and credit towards the teaching load. Two bottlenecks must
        be solved: time is lacking, and scalable offerings and participation
        formats for all lecturers are lacking. Neither is solved by the individual
        teacher but by the consortium: central offerings are built jointly rather
        than being recreated at every chair; exchange forums and communities of practice provide
        peer feedback and shared materials. Concretely this means: a guideline
        value for credit (for example one semester hour per week per 20 supervised
        portfolio students), release from teaching in the first run of a new
        format, time for participation in exchange formats and further training as
        a prerequisite for the use of new formats -- not as an obligation for all.
        Appointments and teaching awards should make this work visible; otherwise
        innovation remains individual commitment.
  \item \textbf{Support open, sovereign infrastructure.}
        Open interfaces, open standards and exit clauses are conditions of every
        procurement, not later wishful thinking. Data must not be held by
        third-party providers outside the EU; a change of provider must be possible
        without data loss. Where equal performance is achievable, open source
        applies; operation and further development should take place within
        consortium infrastructure.
\end{enumerate}

The six recommendations are not a project list but a structural programme. The
university should not shy away from questioning and rethinking everything in
context: learning goals, training and education, the outcome of study and the
university's self-understanding -- which values it embodies and which attitude it
forms. Standards must apply to entire degree programmes and as far as possible
throughout the institution: how AI is permitted and documented in examinations,
how product and process shares are weighted, how access, accessibility and
resource consumption are secured. The teaching concepts that are needed have been
known for decades: formative examinations, feedback loops, portfolios. They were
not implemented because the university functioned without them. That is exactly
what is changing now.

The institution must strengthen the ability to interpret, shape and take
responsibility for the change. Its task is not to prepare students for the tools of
today but to enable them to pose and work on the questions of tomorrow. Critical
thinking and common sense cannot be delegated to AI; they must be taught,
practised and examined. The Noimocene is thus not a roadmap but a reminder: the
institution must organise the mind, not only the tools.

\section*{Acknowledgements}

This paper was written by me but is strongly shaped by conversations in Göttingen
and with colleagues from research, teaching and infrastructure. I thank everyone
who contributed through questions, criticism and practical insights.

DeepSeek V4.1 supported the discussion of content as well as the linguistic and
structural revision. The substantive review and selection as well as
responsibility for the article lie entirely with me.

\begin{tcolorbox}[colback=gray!5,colframe=gray!40,title=About the Author,arc=1mm,boxrule=0.4pt,left=6pt,right=6pt,top=6pt,bottom=6pt]
\noindent
\begin{minipage}[t]{0.22\linewidth}
\vspace{0pt}
\includegraphics[width=\linewidth]{Julian.jpg}
\end{minipage}\hfill
\begin{minipage}[t]{0.74\linewidth}
\vspace{0pt}
\small\raggedright
\textbf{Prof.\ Dr.\ Julian Kunkel} is Professor of Computer Science at the
Georg-August-Universität Göttingen and Coordinator of the AI Service Centre
KISSKI. From 2024 to 2027 he serves as Dean of Studies in the Computer Science
teaching unit of the university. He is a deputy director of the GWDG, heads the
High-Performance Computing working group and researches parallel I/O systems,
the convergence of high-performance computing and cloud, AI services,
performance analysis, the management of cluster systems and scientific
software development. He is a founding member of IO500, the Virtual Institute
for I/O (VI4IO) and the HPC Certification Forum.

In teaching he deals with AI methods in science, high-performance data analysis,
scalable systems and good scientific practice.

\medskip
\noindent
Contact: \href{mailto:julian.kunkel@gwdg.de}{julian.kunkel@gwdg.de}
\end{minipage}
\end{tcolorbox}